\documentclass[11pt,letterpaper]{article}

\newcommand*{\AuthorNames}{Xing Liu}
\newcommand*{\AuthorAffiliation}{College of Electrical Engineering, Sichuan University, Chengdu 610065, China}
\newcommand*{\AuthorEmail}{liuxing4@126.com}

\usepackage[T1]{fontenc}
\usepackage{lmodern}
\usepackage[includefoot,hmargin=1.04in,top=1.04in,bottom=1.04in,footskip=24pt]{geometry}
\usepackage{amsmath,amssymb,amsthm}
\usepackage{booktabs,caption}
\usepackage{microtype}
\usepackage{cite}
\usepackage[hidelinks,bookmarksnumbered=true]{hyperref}
\hypersetup{
  pdftitle={Integer Convolution Kernels and Strict Improvements of the Delsarte Linear Programming Bound for Binary Codes},
  pdfauthor={\AuthorNames},
  pdfsubject={Coding theory and combinatorics},
  pdfkeywords={Binary codes, Delsarte linear programming, Hamming association scheme, Krawtchouk polynomials, Walsh transform}
}
\renewcommand{\arraystretch}{1.1}

\allowdisplaybreaks[1]

\newtheorem{theorem}{Theorem}
\newtheorem{lemma}[theorem]{Lemma}
\newtheorem{proposition}[theorem]{Proposition}
\newcommand{\F}{\mathbb F}
\newcommand{\Z}{\mathbb Z}
\newcommand{\E}{\mathbb E}
\newcommand{\one}{\mathbf 1}
\newcommand{\wt}{\operatorname{wt}}
\newcommand{\LP}{\operatorname{LP}}
\newcommand{\dist}{\operatorname{dist}}
\newcommand{\Ak}{\mathcal A}
\newcommand{\Acode}{A_2(n,6)}
\newcommand{\gap}{\mathcal G_n}
\newcommand{\eps}{\epsilon}
\newcommand{\card}[1]{\lvert#1\rvert}
\newcommand{\labelsection}[1]{Section~\ref{#1}}

\title{\bfseries Integer Convolution Kernels and\\
  Strict Improvements of the Delsarte\\
  Linear Programming Bound for Binary Codes}
\author{\AuthorNames}
\makeatletter
\renewcommand{\@maketitle}{%
  \begingroup
  \centering
  {\LARGE\@title\par}
  \ifx\AuthorNames\empty\else
    \vskip 1.2em{\large\@author\par}
    \ifx\AuthorAffiliation\empty\else\vskip 3pt{\small\AuthorAffiliation\par}\fi
    \ifx\AuthorEmail\empty\else\vskip 2pt{\small\texttt{\expandafter\detokenize\expandafter{\AuthorEmail}}\par}\fi
  \fi
  \vskip 1.25em{\@date\par}
  \endgroup
  \vskip .75em}
\makeatother
\date{December 21, 2026}

\begin{document}
\maketitle
\begin{abstract}
For every even $n\ge18$ we prove $A_2(n,6)\le\lfloor R_n\rfloor-1$ for unrestricted binary codes. Here $R_n$ is the optimum of the Delsarte linear program restricted to even distances and augmented by $x_n+x_{n-2}\le1$, where $x_i$ denotes the mean number of codewords at distance $i$ from a codeword. We show that $R_n$ equals the Roos--de Vroedt bound. An integer-valued convolution residual bounds the gap $R_n-A_2(n,6)$ from below by $2^n/n^{(1/4+\delta)\sqrt n}$ for every $\delta>0$ beyond an explicit threshold. For integers $X\ge10^{20}$ the gap exceeds $2^n/n^{\lfloor X^{1/10}\rfloor+18}$ outside a set of $O(X/(\log X)^7)$ even lengths in $[X,2X]$ specified by congruences. On a set of relative density one third among even lengths, the gap is at least $(64-1728/(n+9))2^{n-1}/n^6$ for $n\ge170$. The bound $\lfloor R_n\rfloor-1$ improves on both recursive Johnson bounds considered here on a set of relative density $0.933813\ldots$. Exact certificates give $A_2(24,6)\le24096$, $A_2(26,6)\le84236$ and $A_2(28,6)\le291230$. Local packing improves $\lfloor R_n\rfloor$ at exactly 21 of the 154 even lengths from 18 to 324, giving in particular $A_2(36,6)\le48152788$ and $A_2(62,6)\le1133420462135044$.

\end{abstract}


\section{Introduction}
Let $A_2(n,d)$ be the maximum size of a binary code of length $n$ and minimum distance at least $d$, with no linearity assumption. The Delsarte linear program (LP) \cite{del} replaces a code by its distance distribution. This relaxation retains positive definiteness and discards the integrality of many local counts. We ask how much is lost at minimum distance six, even after imposing one of the simplest packing constraints.

For even $n$, consider a nonempty code of even-weight words with minimum distance at least six. Let $x_i$ be the average number of codewords at distance $i$ from a codeword. Two words within distance two of the same vertex would be at distance at most four from each other. Applying this observation at the complement of each codeword gives
\begin{equation}
 x_n+x_{n-2}\le1. \label{eq:matching}
\end{equation}
Write $\LP(n,d)$ for the ordinary two-point optimum and $R_n$ for the optimum at distance six with odd distances excluded and \eqref{eq:matching} imposed. Puncturing and appending a parity bit justify the even-weight restriction for arbitrary binary codes (\labelsection{sec:LP}). Unless stated otherwise, $n$ is even and $n\ge18$.

\begin{theorem}[Strict improvement and quantitative gaps]\label{thm:main}
For every even $n\ge18$,
\begin{equation}\label{eq:main}
 A_2(n-1,5)=\Acode\le \lfloor R_n\rfloor-1\le\lfloor\LP(n,6)\rfloor-1.
\end{equation}
The value of $R_n$ is given by \eqref{eq:R}. Put $\gap=R_n-\Acode$.
For every real $\delta>0$ and every even length satisfying the indicated threshold,
\begin{equation}\label{eq:unif}
 \gap\ge\frac{2^n}{n^{(1/4+\delta)\sqrt n}}
 \qquad\left(n\ge\max\left\{10^{20},e^{2/\delta},(44/\delta)^2\right\}\right).
\end{equation}
There is an absolute constant $C>0$ such that for every integer $X\ge10^{20}$,
the set $E_X$ defined by the residue tests in \labelsection{sec:sieve} satisfies
\begin{equation}\label{eq:dense}
 |E_X|\le\frac{CX}{(\log X)^7},\qquad
 \gap>\frac{2^n}{n^{\lfloor X^{1/10}\rfloor+18}}
 \quad(n\in[X,2X]\cap 2\Z,\ n\notin E_X).
\end{equation}
The lengths selected by Proposition~\ref{prop:third} have relative density $1/3$
among even integers. For each such length $n\ge170$,
\begin{equation}\label{eq:third}
 \gap\ge\left(64-\frac{1728}{n+9}\right)\frac{2^{n-1}}{n^6}.
\end{equation}
\end{theorem}

In particular, \eqref{eq:unif} gives $\gap\ge 2^{n-(1/4+o(1))\sqrt n\log_2 n}$.
The estimate in \eqref{eq:dense} uses smaller Hamming balls. Membership in $E_X$
can be determined without computing $\Acode$. Here and below $\log$ denotes
the natural logarithm unless its base is indicated.

The cutoff in \eqref{eq:main} matters. For example, at $n=16$ a Nordstrom--Robinson code has 256 words and meets the corresponding augmented bound \cite{rv,br}. Our estimates concern an additive gap at fixed distance. They leave the leading term $R_n\sim 2^n/n^2$ intact and make no assertion about rates at fixed positive relative distance.

\begin{theorem}[Short codes]\label{thm:records}
For unrestricted binary codes,
\begin{align*}
 A_2(23,5)=A_2(24,6)&\le 24\,096,\\
 A_2(25,5)=A_2(26,6)&\le 84\,236,\\
 A_2(27,5)=A_2(28,6)&\le 291\,230 .
\end{align*}
\end{theorem}

Table~\ref{tab:record} compares these bounds with earlier results.
For six larger lengths, Proposition~\ref{prop:pair} gives bounds by conditioning on a vertex and its complement.
At lengths 36 and 62, Proposition~\ref{prop:outer} improves them by
$651\,945$ and $2\,584\,288\,284\,978$, respectively.

\subsection{Prior Work and Scope of the Improvements}
Best \emph{et al.} \cite{best} introduced several useful restrictions on distance distributions. Roos and de Vroedt \cite{rv} combined such constraints with dual polynomials for distances four and six. Their distance-six polynomial is the starting point of our analysis. We give a matching feasible distribution for the LP with \eqref{eq:matching}, then exclude the largest integer allowed by its optimum.

The improved Johnson bound and refinements using uncovered points offer complementary comparisons \cite{mel02,mel07}. Semidefinite programs based on triples and quadruples can give stronger numerical bounds \cite{sch,gms,tsdp}. The online table of Brouwer \cite{br} and the table of Agrell, Vardy, and Zeger \cite{avz} provide reference values for short codes. Two recent preprints by Chen, Zhu, and Long \cite{czl} and by Tseng and Yu \cite{ty} use coset integrality at a prescribed code size. Freitas \cite{fr} also uses Walsh congruences at length 22. We use the subspace inequality of \cite{czl,ty} explicitly. The comparison in \labelsection{sec:compare} includes both preprints, since their numerical tables differ.

\subsection{Proof Strategy and Organization}
Section~\ref{sec:LP} determines $R_n$. Section~\ref{sec:strict} introduces the integer residual $w=Z\one-P\one_C$ associated with the dual polynomial $P$. Its mean is proportional to the gap and controls the fraction of vertices where $w\ne0$. A projection of $w$ and subspace inequalities at small lengths prove \eqref{eq:main}.

The three gap estimates in Theorem~\ref{thm:main} build on this observation. A local congruence modulo three gives \eqref{eq:third} in Section~\ref{sec:arith}. If the gap were too small, $w$ would vanish on entire balls and their antipodal images. Section~\ref{sec:unif} rules this out using prime powers, proving \eqref{eq:unif}. Section~\ref{sec:sieve} uses a sieve to show that smaller balls suffice for most lengths, giving \eqref{eq:dense}.

Section~\ref{sec:short} proves Theorem~\ref{thm:records} using vertices and cosets. Section~\ref{sec:compare} compares the bounds and introduces local packing near the complement of a codeword. Appendices~\ref{app:finite} and~\ref{app:plain} give the finite calculations and the ordinary LP optimum. Appendices~\ref{app:pair} and~\ref{app:outer} develop the complementary-pair and local packing bounds.

\section{The Two-Point Program and Its Augmentation}\label{sec:LP}
\subsection{Conventions}
Write $\wt$ for Hamming weight and put $K_i(j)=[t^i](1-t)^j(1+t)^{n-j}$ and $T=\binom n2$. For $M=|C|$ the distribution is
\[
 x_i=M^{-1}\card{\{(a,b)\in C^2:\wt(a+b)=i\}}.
\]
For a code, $\sum_i x_i=M$. The standard LP maximizes $\sum_i x_i$ subject to $x_0=1$, $x_i\ge0$, $x_i=0$ for $0<i<d$, and $\sum_i K_j(i)x_i\ge0$ for all $j$. Equivalently, the radial function $x_{\wt(z)}/\binom n{\wt(z)}$ has nonnegative Walsh transform. This follows from $\binom ni K_j(i)=\binom nj K_i(j)$. A nonradial feasible function may be averaged over coordinate permutations.

Puncturing a coordinate sums this function over two-point fibers, preserving nonnegativity of the transform, total mass, and the value at zero for $d\ge2$. Conversely, appending parity identifies $\F_2^{n-1}$ with the even-weight group
\[
 H=\{z\in\F_2^n:\wt(z)\ \text{is even}\},\qquad V=|H|=2^{n-1}.
\]
Extension by zero from $H$ duplicates the transform. Since an odd distance increases by one, $\LP(n-1,5)=\LP(n,6)$, and the latter can be optimized over even distances. The corresponding code operations preserve size. We impose \eqref{eq:matching} \emph{after} passing to $H$. All arguments about codes below use an even-weight representative of the same size, obtained by puncturing and appending parity.

Let $\Ak_i$ sum translates by vectors of weight $i$, and let $J=\Ak_n$. Even shells act on $H$ and odd shells map between the two parity classes. Characters of $H$ are indexed by subsets modulo complementation. Level $j$ has minimum representative weight $j\le n/2$ and size
\[
 m_j=\binom nj/(1+\mathbf1_{\{2j=n\}}).
\]
On this level write $z=n-2j$, $\eta_j=(-1)^j$ and $s_j=K_2(j)=(z^2-n)/2$. The eigenvalues of $\Ak_i$ for even $i$ and of $J$ are $K_i(j)$ and $\eta_j$. For a character $\chi_\xi$ of $H$ we use the normalization
\[
 \widehat f(\xi)=\sum_{z\in H} f(z)\chi_\xi(z),\qquad
 (a*f)(z)=\sum_{v\in H}a(v)f(z+v).
\]
Write $\E$ for uniform averaging on the relevant parity class. Counting the intersection size of two pairs gives $\Ak_2^2=TI+(2n-4)\Ak_2+6\Ak_4$, hence
\begin{equation}
 6K_4(j)=s_j^2-(2n-4)s_j-T. \label{eq:k4}
\end{equation}

\subsection{The Roos--de Vroedt Polynomial}
Take the unique positive odd integer $u$ with $(u-1)^2<n\le(u+1)^2$. Put $c=n-u^2$ and choose $\eps\in\{-1,1\}$ with $n\equiv u+\eps\pmod4$. Define
\begin{align}
 q&=u-\eps,\quad A=(q-2)^2,\quad B=(q+2)^2,\notag\\
 \gamma&=\eps u,\qquad \beta=\gamma(c+3)/2,\notag\\
 \alpha&=(6n-8-A-B)/4-\gamma,\notag\\
 b&=\{2n(n-1)-(n-A)(B-n)\}/8-\beta,\label{eq:params}\\
 g&=\max(0,\beta,\gamma),\quad Z=b+g,\notag\\
 F&=(n^2-A)(n^2-B)/8.\notag
\end{align}
These are integers. Indeed, $A,B$ are multiples of four and the two terms in the numerator defining $b$ agree modulo eight. Define
\begin{equation}
 P=bI+\alpha\Ak_2+3\Ak_4+\gamma J\Ak_2+\beta J .
 \label{eq:P}
\end{equation}
With $q_\sigma=u-\sigma\eps$ for $\sigma=\pm1$, write
\[
 P_\sigma(z)=
 \frac{[z^2-(q_\sigma-2)^2][z^2-(q_\sigma+2)^2]}8 .
\]
By \eqref{eq:k4} the eigenvalue $P_j$ is $P_{\eta_j}(n-2j)$, with $P_0=F$. For each parity of $j$, the two nonnegative roots are consecutive on its grid of $|n-2j|$, of step four. Thus $P_j\ge0$. We distinguish a level subscript $j$ from a sign subscript $+$ or $-$.

\begin{proposition}\label{prop:opt}
For even $n\ge18$ the augmented LP has value
\begin{equation}
 R_n=VZ/F. \label{eq:R}
\end{equation}
Moreover $0\le P_j\le F$ at every level.
\end{proposition}
\begin{proof}
For an even feasible distribution, let $p_j$ be the mass of the Walsh transform of the radial function on $H$ on level $j$, divided by $V$. Then $p_j\ge0$, $\sum p_j=1$, $p_0=\sum x_i/V$ and $x_i=\sum p_jK_i(j)$ for even $i$. Consequently
\[
 Fp_0\le\sum_j p_jP_j=b+\beta x_n+\gamma x_{n-2}\le Z .
\]
To compare with the distance-six bound of Roos and de Vroedt \cite{rv}, put $C=n(3n-2u^2-12)+(u^2-1)^2+8$. Expansion gives $8b=C$ and
\[
 8Z=\begin{cases}
 C-4u\min(0,c+3),&\eps=-1,\\
 C+4u\max(2,c+3),&\eps=1.
 \end{cases}
\]
The corresponding denominator is $8F=(n^2-A)(n^2-B)$ in each case. To prove attainment, we prescribe $h=x_n$ and $l=x_{n-2}$ so that $\beta h+\gamma l=g$. Choose $(h,l)$ to be $(1,0)$ if $\beta=g>0$, $(0,1)$ if the first rule fails and $\gamma=g>0$, and $(0,0)$ otherwise. Set $p_0=Z/F$. In each parity $\sigma=\pm1$ place the remaining mass at
\[
 j=(n-q_\sigma-2)/2,\qquad j+2 .
\]
The two masses are determined by
\begin{align}
 m&=(1+\sigma h)/2-\mathbf1_{\{\sigma=1\}}p_0,\notag\\
 t&=\sigma l/2-\mathbf1_{\{\sigma=1\}}Tp_0,\notag\\
 p_j&=\frac{t-s_{j+2}m}{s_j-s_{j+2}},\qquad p_{j+2}=m-p_j .
 \label{eq:two}
\end{align}
All other masses vanish. Define $x_i$ by inversion for even $i$, and set $x_i=0$ for odd $i$. Once the masses are shown to be nonnegative, spreading each uniformly over its level will give a positive definite radial function. The prescribed masses and first moments give $x_0=1$, $x_n=h$, $x_2=0$, $x_{n-2}=l$. All four nontrivial nodes are zeros of $P$. Thus $\sum p_jP_j=Z$ yields $x_4=0$, and $\sum p_j\eta_jP_j=Z$ gives
\begin{equation}
 3x_{n-4}=Z-bh-\alpha l-\beta. \label{eq:far}
\end{equation}
It remains to establish nonnegativity. For $18\le n\le168$ the finite check in Appendix~\ref{app:finite} uses exactly \eqref{eq:two}. For $n\ge170$ let $a=\sqrt n\ge13$. Then $u\le a+1\le n/12$, $B\le(a+4)^2\le2n$ and $A<n\le B$. Since $(n-A)(B-n)\le16(u+1)^2$ and $0\le g-\beta\le u(u+2)$,
\begin{equation}
 1.8n^2<8Z<2.1n^2,\qquad 16Z/(n^2-B)<5 .
 \label{eq:rough}
\end{equation}
For instance the lower estimate uses $2n(n-1)-16(a+2)^2$ and the upper one uses $2n(n-1)+8(a+1)(a+3)$. For $j>0$ each factor of $8P_j$ has absolute value at most $(n-2)^2$, and $8F\ge(n^2-2n)^2$. This proves the spectral upper estimate.

For odd $j$ the lower node in $s$ is at most $-1$ and the upper one at least zero. Hence the odd masses are nonnegative. In the even group $m>0$, $t<0$ by \eqref{eq:rough}, and $s_j\ge0$. Its other moment condition reduces to
\[
 (1+h)(n-A)+2l\ge 16Z/(n^2-B).
\]
If $h=1$, subtracting $8Z$ from $(n-A)(n^2-B)$ gives $(n-A-2)n(n-1)\ge0$. Otherwise $n-A\ge2u-4$ by the choice of $h$ and \eqref{eq:params}. Equation \eqref{eq:far} vanishes when $h=1$. When $h=0$, $\beta\le0$ and $Z>\alpha$ by \eqref{eq:rough} and $\alpha\le 3n/2+u$.

Finally, at each nontrivial node $j$ put $r=n/2-j\le(a+4)/2$. The logarithm of $\binom n{n/2}/\binom nj$ is at most
\[
 \sum_{i=1}^r\frac{2i-1}{n/2-i+1}
 \le \frac{(a+4)^2}{2(n-a-2)}\le\frac{289}{308}<1 .
\]
The central binomial estimate $\binom n{n/2}\ge2^n/\sqrt{2n}$ follows by induction. For $6\le i\le n-6$, orthogonality and $\binom n6\ge (1-15/n)n^6/720>n^6/800$ give
\begin{align*}
 \frac{|K_i(j)|}{\binom ni}
 &\le\sqrt{\frac{2^n}{\binom nj\binom ni}}
 <\frac{1}{n^2}\sqrt{\frac{4000}{n^{3/2}}}<\frac ZF .
\end{align*}
The constant node therefore dominates the sum of all negative terms in each interior $x_i$. This proves feasibility and optimality.
\end{proof}

\section{Integral Constraints and Strict Improvement}\label{sec:strict}
\subsection{An Integer Residual}
Fix a nonempty code $C\subseteq H$ of size $M$ and minimum distance at least six. Let $f=\one_C$, $\rho=M/V$, and
\begin{equation}
 v=\Ak_2 f,\quad w=Z\one-Pf,\quad y=Z-F\rho=\E w .
 \label{eq:wdef}
\end{equation}
Thus $R_n-M=Vy/F$. We have $0\le f+v\le1$ by packing. Set
\[
 Y_j=m_j^{-1}\sum_{\xi\ {\rm at}\ j}\widehat f(\xi)^2,
 \qquad \pi_j=m_jY_j/V^2 .
\]
Parseval gives $\pi_0=\rho^2$ and $\sum\pi_j=\rho$. Since $x_2=x_4=0$, we have $\E[f\,Pf]=\rho(b+\beta x_n+\gamma x_{n-2})$. The nonnegativity of the spectrum and \eqref{eq:matching} give
\begin{align}
 \sum_{j>0}P_j\pi_j
 &=\E[f\,Pf]-F\rho^2\le \rho y, \label{eq:budget}\\
 0\le\E[f(g-\beta Jf-\gamma Jv)]&\le \rho y. \label{eq:pair}
\end{align}
The left sides of \eqref{eq:budget} and \eqref{eq:pair} sum to $\rho y$. Since $w$ is integral and $0\le P_j\le F$, we obtain
\begin{equation}
 \E|w|\le\E w^2=y^2+\sum_{j>0}P_j^2\pi_j
 \le y^2+F\rho y=Zy. \label{eq:ww}
\end{equation}
In particular $\Pr(w\ne0)\le Zy$. We first exploit the spectral bound \eqref{eq:budget} at fixed $M$, then use \eqref{eq:ww} to bound the gap directly.

\subsection{Integer Kernels and Subspaces}
For any integer kernel $a$ on $H$, put $r=M\widehat a(0)\bmod V$ in $[0,V-1]$. Then
\begin{equation}
 \sum_{\xi\ne0}\widehat a(\xi)^2\widehat f(\xi)^2\ge r(V-r).
 \label{eq:general}
\end{equation}
Indeed, if $l=\lfloor M\widehat a(0)/V\rfloor$, then
$(a*f-l)(a*f-l-1)\ge0$ pointwise. Summing and using Parseval proves \eqref{eq:general}. For fixed $M$, permutation averaging gives a linear constraint on $x$ since
$m_jY_j=M\sum_i x_i K_j(i)/(1+\mathbf1_{\{2j=n\}})$.

Let $W\le\widehat H$ have dimension $k$, let $W_j$ count its elements at level $j$, and put $r_W=M\bmod 2^k$. Substitution of $a=\one_{W^\perp}$ into \eqref{eq:general} and averaging over permutations gives the projection inequality of \cite{czl,ty}
\begin{equation}
 \sum_{j>0}W_j Y_j\ge r_W(2^k-r_W). \label{eq:W}
\end{equation}
Every $Y_j$ is at least $\delta_M=M\bmod 2$, since a Walsh sum has the parity of $M$. Hence if $\lambda_W\ge0$ and $D_j\ge\sum_W\lambda_W W_j$ for all $j>0$, then
\begin{align}
 \sum_{j>0}D_jY_j&\ge\mathcal L_M(D;\lambda), \label{eq:charge}\\
 \mathcal L_M(D;\lambda)
 &=\delta_M\sum_{j>0} D_j +\sum_W\lambda_W
 \big[r_W(2^{k_W}-r_W)-\delta_M(2^{k_W}-1)\big].\notag
\end{align}
Here $k_W=\dim W$. This retains the contribution of all unused levels for odd $M$.

For a single nonzero $W$, \eqref{eq:budget} and \eqref{eq:W} imply
\begin{equation}
 r_W(2^k-r_W)\min_{j>0:W_j>0}\frac{m_j P_j}{W_j}
 \le M(ZV-FM). \label{eq:triple}
\end{equation}
A useful choice is $k=\min\{j:P_j=0\}-1$. Take the even subspace on each of $\lfloor k/2\rfloor$ disjoint triples, and one free coordinate if $k$ is odd. The support uses fewer than $n$ coordinates and every weight is at most $k<n/2$. Consequently
\begin{equation}
 \sum_j W_j t^j=(1+3t^2)^{\lfloor k/2\rfloor}(1+t)^{k\bmod 2}.
 \label{eq:Wpoly}
\end{equation}

\subsection{A Projection of the Residual}
Write $\|x\|_{\Z}=\dist(x,\Z)$. For $k\ge1$ with $s=n-2k>\sqrt B$ put $D_k^*=(s^2-A)(s^2-B)/8$.
\begin{lemma}\label{lem:proj}
Every code as above satisfies
\begin{equation}
 R_n-M\ge\frac{2^{k-1}D_k^*}{ZF}
       \left\|\frac{R_n}{2^{k-1}}\right\|_{\Z}. \label{eq:proj}
\end{equation}
\end{lemma}
\begin{proof}
Sum $f,w$ over each fiber with its first $k$ coordinates fixed, obtaining $f_k,w_k$ on $\F_2^k$. Let $J_k$ be complementation there and put $L=(n-k)I+A_\square$, where $A_\square$ is the cube adjacency matrix. Characters supported in the first $k$ coordinates survive summation. Adding the complement removes odd frequencies. Therefore
\[
 (I+J_k)w_k=-\tfrac18(L^2-AI)(L^2-BI)\big((I+J_k)f_k-2^{1-k}R_n\one\big).
\]
For $a=\sqrt A,\sqrt B$ the reverse triangle inequality gives
$\|(L\pm aI)h\|_1\ge(s\pm a)\|h\|_1$ in the counting norm. Apply these four bounds successively. The last parenthesis has norm at least $2^k\|2^{1-k}R_n\|_\Z$, while the left side has norm at most $2VZy$ by \eqref{eq:ww}. This proves the claim.
\end{proof}

\subsection{Proof of the Strict Inequality}
We use Lemma~\ref{lem:proj} for large $n$. The key is to keep the distance to the nearest integer in \eqref{eq:proj} away from zero. For $n\ge170$ put $a=\sqrt n$ and write $\nu_2$ for the 2-adic valuation. The four positive factors $n\pm\sqrt A,n\pm\sqrt B$ multiply to $8F$. In each same-sign pair the smaller power of two dividing a factor is at most four, since the difference is four. Of the two remaining powers, the smaller divides a nonzero difference at most $2(a+4)$. It follows that
\begin{align*}
 2^{\nu_2(F)}
 &\le4(n+a+4)(a+4)<0.45n^2\\
 &<(n-2)^2/2.1\le F/Z .
\end{align*}
The second inequality follows by dividing by $n^2$ and evaluating the decreasing function at $a=13$. Thus the odd part of $F$ exceeds $Z$. Take $k=(n-u-5)/2$, so $n-2k=u+5>\sqrt B$. The rational $R_n/2^{k-1}=2^{n-k}Z/F$ cannot be an integer, since the odd part of $F$ would have to divide $Z$. Its denominator divides $F$, so its distance to $\Z$ is at least $1/F$. Since $D_k^*\ge1$, $ZF^2<n^{10}/128$ and $u\le a+1$, the right side of \eqref{eq:proj} exceeds
\[
 2^{n/2-\sqrt n/2+3}/n^{10}>1.
\]
The last expression is increasing for $n\ge170$ and exceeds one at 170.

For $18\le n\le54$ the integer $M=\lfloor R_n\rfloor$ violates \eqref{eq:triple} with \eqref{eq:Wpoly}. For instance, at $n=18$ we have $M=682$, $k=4$, $W_2=6$, $W_4=9$ and $r_W=10$. The two sides of \eqref{eq:triple} are $5875200$ and $5237760$, respectively. For $56\le n\le168$ the candidate size violates \eqref{eq:proj} for $k=(n-u-9)/2$. Appendix~\ref{app:finite} gives the integer comparisons for both ranges. A larger code contains an $M$-word subcode. This proves \eqref{eq:main}.

\section{Congruences and Quantitative Gaps}\label{sec:arith}
The strict inequality \eqref{eq:main} excludes a single candidate size. We next obtain quantitative bounds by forcing a convolution of $w$ to take values in a nonzero residue class.
\subsection{A Deterministic Modular Kernel}
Let $p>1$ be odd. Choose signed integers $a_i$, supported on indices of one parity, such that
\[
 P_j\sum_i a_iK_i(j)\equiv0\pmod p\qquad(j\text{ even}).
\]
Put $U=(I+J)\sum_i a_i\Ak_i$, $D=2\sum_i\binom ni a_i$, $L=2\sum_i\binom ni|a_i|$ and $r=ZD\bmod p$. If $r\ne0$, then
\begin{equation}
 R_n-M\ge \frac VF\,\frac{2r(p-r)}{pZL-(2r-p)D}.
 \label{eq:oddmod}
\end{equation}
Indeed $UP\equiv0$ by Walsh inversion, since two is invertible modulo $p$. An odd shell sends functions on $H$ to the odd coset. Equivalently, translate its output by a fixed unit vector to return to $H$. Thus $Uw\equiv r$, $\E Uw=Dy$ and $\E|Uw|\le LZy$. For $t\equiv r\pmod p$, the two supporting values $r-p,r$ give
\[
 p|t|\ge 2r(p-r)+(2r-p)t .
\]
Taking means proves \eqref{eq:oddmod}, whose denominator is positive since $|D|\le L$.

If $p\le n$ is an odd prime with $p\mid F$, $p\nmid Z$, form over $\F_p$ the polynomial
\begin{equation}
 a(z)=\prod_{\substack{t\in\F_p\\(t^2-A)(t^2-B)\ne0}}(z-t).
 \label{eq:polymod}
\end{equation}
It has degree at most $p-1$, a single parity, and $a(n)\ne0$. Expand in $K_i$ as polynomials in $z=n-2j$. The leading coefficient of $K_i$ is $1/i!$ for $i<p$. Lift the coefficients of any nonzero scalar multiple to least absolute residues. This gives the required kernel. The expansion uses $zK_i=(i+1)K_{i+1}+(n-i+1)K_{i-1}$.

\subsection{A Local Test Modulo Three}
A local congruence gives an explicit bound on a set of positive density. The coefficient of $\Ak_4$ in \eqref{eq:P} vanishes modulo three, leaving only $f,v$ and their translates by $J$.
\begin{proposition}\label{prop:third}
Let $s=(Z-\alpha-\gamma)\bmod3$ for even $n\ge18$. If $s=1$ or $2$, then
\begin{equation}
 \gap\ge\frac VF\frac{4TZ-2F}{(Z+3-2s)F+4T}.
 \label{eq:local3}
\end{equation}
Let $D(N)$ count the even $18\le n\le2N$ for which $s\ne0$.
For every integer $N\ge0$,
\[
 -66\lfloor\sqrt N\rfloor-32
 \le 3D(N)-N\le132\lfloor\sqrt N\rfloor+130 .
\]
In particular these lengths have relative density $1/3$ among even integers.
\end{proposition}
\begin{proof}
The event $v=Jv=1$ has probability at least $2T\rho-1$. On this event $f=Jf=0$, so $w\equiv s\pmod3$. For all integral $w$, $w^2+(3-2s)w\ge0$, with value at least two on that event. Hence $(Z+3-2s)y\ge4T\rho-2$ by \eqref{eq:ww}. Solving for $y$ proves the bound.

To remove $u$ and $s$ from the right-hand side, suppose $n\ge170$ and
$s\in\{1,2\}$. Expanding \eqref{eq:params} gives
\[
 8Z=2n^2-12n-2u^2+c^2+9+8g .
\]
Since $|c|\le2u+1$, $0\le g\le u(u+2)$ and
$(u+1)^2\le(\sqrt n+2)^2\le2n$, we obtain
\[
 2n^2-16n\le8Z\le2n^2+16n,\qquad 0<8F\le n^4 .
\]
Using $2T=n(n-1)$ and $3-2s\le1$, we bound both
parts of \eqref{eq:local3} separately.
\begin{align*}
 4(4TZ-2F)
 &\ge n(n-1)(2n^2-16n)-n^4\ge n^3(n-18),\\
 256F\bigl((Z+3-2s)F+4T\bigr)
 &\le n^8(n^2+8n+4)+64n^6\le n^9(n+9).
\end{align*}
The denominator is positive because $Z>1$. Consequently
\[
 \frac{n^6\gap}{V}\ge64\,\frac{n-18}{n+9}
 =64-\frac{1728}{n+9},
\]
which proves the gap estimate in \eqref{eq:third}. It remains to count the lengths with $s\ne0$.

For clarity the following table lists the residue of $s$ modulo three by direct substitution into \eqref{eq:params}.
\begin{center}
\begin{tabular}{@{}lccc@{}}\toprule
Branch $\backslash$ $u\bmod3$ &0&1&2\\\midrule
$\eps=-1,\ c<-3$ &0&0&$1+c$\\
$\eps=-1,\ c\ge-3$ &0&$-c$&$1-c$\\
$\eps=1,\ c<-1$ &0&$-1-c$&$-1-c$\\
$\eps=1,\ c\ge-1$ &0&$1+c$&0\\\bottomrule
\end{tabular}
\end{center}
To count these lengths, put $e_k=2(3k+1)^2$. The indices
$e_k<t\le e_{k+1}$, with $n=2t$, correspond to
$u=2i+1$ for $i=3k+1,3k+2,3k+3$. For each $i$ consider the two progressions
\[
 n=4i^2+2+2j+\delta,\qquad 0\le j<6k,\qquad \delta\in\{0,4i\}.
\]
They have $c\le-5$ and $c\ge1$, respectively. In each progression,
six consecutive indices give each pair $(\eps,c\bmod3)$ once.
For $k\ge1$, the counts per block of six indices are $(0,2,4)$ in the first progression and $(0,4,2)$ in the second, in order of $u\bmod3=0,1,2$. Thus the two progressions together contribute no selected lengths when $3\mid u$ and $6k$ otherwise. For $k=0$ both progressions are empty. Thus at least $12k$ and at most
$12k+30$ of the $e_{k+1}-e_k=36k+30$ indices qualify.
Since $D(e_0)=0$, summing gives
$-30k-2\le3D(e_k)-e_k\le60k-2$.
For $e_k\le N<e_{k+1}$, each additional index changes the
discrepancy by $-1$ or $2$, and $k\le\lfloor\sqrt N\rfloor$.
This proves the claimed bounds, the cases $N<2$ being immediate.
In particular $D(N)/N\to1/3$.

\end{proof}

\section{A Uniform Gap of Nearly Full Exponential Order}\label{sec:unif}
Write $W_n(R)=\sum_{i=0}^{R}\binom ni$ for the volume of a Hamming
ball and set $R_\ast=\lfloor u/2\rfloor+4$. We prove the following
explicit form of \eqref{eq:unif} for every even $n\ge10^{20}$.
\begin{equation}\label{eq:radius}
 \gap>\frac{V}{F n^{14}W_n(R_\ast)} .
\end{equation}
Suppose the gap is too small. Then $w$ vanishes on most balls of this radius and on their antipodal images. At such a center a low-degree spectral multiplier gives a congruence among local counts. First we show that $q$ can have no odd prime divisor. For $q$ a power of two we instead use all prime powers dividing $(q/2-1)(q/2+1)$ at a common center. A moment bound makes the resulting congruences incompatible with the number of uncovered neighbors.

\subsection{Local Congruences With Prime Powers}
Fix an even $n\ge10^{20}$. For a code as in \eqref{eq:wdef}
suppose that, for an integer $R\ge1$,
\begin{equation}\label{eq:tiny}
 y\le\frac{1}{n^{14} W_n(R)} .
\end{equation}
We will obtain a contradiction for $R=R_\ast$.
Several estimates also apply with a smaller radius in
\labelsection{sec:sieve}. Extend $w$ by zero off $H$. Call a
center \emph{clear} if $w$ and $Jw$ vanish throughout its ball
of radius $R$. For a uniformly chosen center in either parity class,
\eqref{eq:ww}, a union bound and \eqref{eq:rough} give
\begin{equation}\label{eq:clear}
 \Pr(\text{center is not clear})\le 2ZyW_n(R)\le n^{-11}.
\end{equation}
Indeed, for each fixed translate the chance of a nonzero value
is at most $Zy$. From $1.8n^2<8Z<2.1n^2$ and
$(n^2-2n)^2\le8F\le n^4$ we also have
$n^{-2}\le\rho=(Z-y)/F\le3n^{-2}$ and $T\rho\ge3/4$.

A rational number is $p$-integral if its reduced denominator is prime to $p$. We take congruences in this ring at integer arguments. The construction below places no size restriction on $p^a$. The support restriction enters only when we apply it to a code.
\begin{lemma}\label{lem:lift} Let $n\ge0$ be any integer, $p$ an
odd prime, $a\ge1$ an integer, $m=p^a$, $L=2a-1$, $\lambda=p^{a-1}$.
There exist polynomials $H_m$ and $U_m$ over the rationals, taking $p$-integral values on integers, of degrees at most $m-2$ and $3m$ respectively. Both satisfy $t^2 H_m(t)\equiv t^2 U_m(t)\equiv\lambda t\pmod{p^L}$. The polynomial $U_m$ is odd, with $U_m(n)=0$ if $m\mid n$, and $nU_m(n)=\lambda$ otherwise.
\end{lemma}
\begin{proof}
Define
\[
 B_m(t)=\binom{t-1}{m-1},\qquad
 H_m(t)=\lambda\frac{1-B_m(t)}{t}.
\]
The quotient is polynomial because $B_m(0)=1$. For any nonzero
integer $t$ of valuation $j=\nu_p(t)<a$, the identity
$tB_m(t)=m\binom tm$ implies $\nu_p(B_m(t))\ge a-j$.
When $j\ge a$, the product
$B_m(t)=\prod_{i=1}^{m-1}(1-t/i)$ is congruent to one
modulo $p^{j-a+1}$. Thus $H_m$ takes $p$-integral values on all
integers, including at $0$, where $H_m(0)=\lambda\sum_{i=1}^{m-1}1/i$.
Moreover
\begin{align*}
 t^2H_m(t)&\equiv\lambda t\pmod{p^L},\\
 tH_m(t)&\equiv\lambda\pmod{p^{L-j}}\quad(j<a).
\end{align*}
Both congruences remain valid for the odd part
$H_o(t)=(H_m(t)-H_m(-t))/2$.
It remains to prescribe the value at $n$.

If $m\nmid n$, put $j=\nu_p(n)$, $G(t)=B_m(t)B_m(-t)$,
and let
\begin{align*}
 c_0&=\frac{\lambda/n-H_o(n)}{1-G(2n)},\\
 U_m(t)&=H_o(t)+c_0\big[G(t-n)-G(t+n)\big].
\end{align*}
Then $nU_m(n)=\lambda$. The denominator is a $p$-unit and
$\nu_p(c_0)\ge L-2j\ge0$. When $\nu_p(t)\ge j$, the factor
$t^2$ supplies the missing $2j$ powers of $p$. Otherwise
$\nu_p(t\pm n)=\nu_p(t)$, so that $t^2G(t\pm n)$ is divisible
by $p^{2a}$.

When $m\mid n$, we replace $H_o$
by the odd polynomial
\[
 H_*(t)=H_o(t)\left(1-
 \frac{B_m(t)B_m(-t)}{B_m(n)B_m(-n)}\right)
\]
for the first congruence. Indeed the denominator is a $p$-unit
and $p^{2a}$ divides $t^2B_m(t)B_m(-t)$ for all integers $t$.
Set $U_m=H_*$ in this case, so that $U_m(n)=0$.

\end{proof}

\paragraph{From polynomials to local counts.}
Each multiplier $U_m(z)$ or $H_m(z^2-4)$ has degree at most $3m$
and takes $p$-integral values at $z=n-2i$ for all integers $i$.
For $a=1$ we first reduce modulo $z^p-z$ to degree at most
$p-1$. The polynomial coefficients are then $p$-integral since
$(p-1)!$ and the denominators in the correction terms are
$p$-units. This reduction preserves parity and values modulo $p$. We use it only to bound the support of the operator. Exact evaluations such as $nU_m(n)=\lambda$ when $m\nmid n$ refer to the original polynomial.
For $a>1$ we keep the original polynomials. If the degree is at
most $R\le n$, finite differences give a $p$-integral expansion
in $\binom is$ for $s\le R$. The same holds in the Krawtchouk
basis because
\[
 K_s(i)=\sum_{j=0}^s(-2)^j\binom{n-j}{s-j}\binom ij .
\]
For a function $\psi$ on the grid $z=n-2i$, denote by $\mathcal T_\psi$ the full-cube operator with Walsh multiplier $\psi(n-2i)$ at weight $i$. If $\psi(n-2i)=\sum_{s\le R}\psi_sK_s(i)$, then $\mathcal T_\psi=\sum_{s\le R}\psi_s\Ak_s$. For $\psi$ of definite parity, the identity $K_s(n-i)=(-1)^sK_s(i)$ selects shells of the same parity as $\psi$.

Extend $f$ by zero off $H$. For such a $\psi$ with shell indices at most $R$, $\mathcal T_\psi$ annihilates $w$ and $Jw$ at a clear center $x$ of the output parity. For $\sigma=\pm1$ this gives
\[
 (1+\sigma)Z\psi(n)\equiv
 [\mathcal T_{\psi P_\sigma}(I+\sigma J)f](x)\pmod{p^L}.
\]
Indeed, $\mathcal T_\psi$ sends $\one_H$ to the constant $\psi(n)$ on the output coset, and $I+\sigma J$ selects precisely the frequencies on which $P$ has multiplier $P_\sigma$. The support restriction applies to $\psi$ alone. Fourier inversion is valid modulo $p^L$ since $2$ is a unit.

\subsection{Reduction to a Power of Two}
Set $x=n-A$, $z_0=B-n$, $Q=n(n-1)$, $\beta_*=\beta-g$ and
$C_0=x-z_0+xz_0/2+4\beta_*$. Expansion gives
\begin{align}
 8(F-TZ)&=QC_0-xz_0,\label{eq:exp}\\
 8Z&=3n^2-(2+A+B)n+AB-8\beta_* .\label{eq:expandZ}
\end{align}
Here $x\ge2$, $z_0\ge0$, $x+z_0=8q$ and
$xz_0\le16q^2\le32n$. In particular $C_0\le8q+8q^2\le9n$
since $q\le\sqrt n+2$. For $\beta_*=0$ we have
$C_0=x+(x-2)z_0/2$. Otherwise
\[
 C_0=6u^2+(2\eps-2)u+7c-(29+c^2)/2 .
\]
If $x>2$, the first expression is at least $x+z_0=8q$ since $x$ is even and hence at least four. The second exceeds $20$ by $|c|\le2u+1$ and
$u\ge\sqrt n-1$. Hence $C_0\ge20$ in either case and
\eqref{eq:exp} gives $F>(T+2)Z$.

Now take $R=R_\ast$. If $x=2$, substitution gives $\eps=-1$,
$r_0=u-1\equiv2\pmod4$, $n=r_0^2+2$, $\beta_*=0$ and
$F=(T+1)Z$. The indicator $h=\one-f-v$ has mean $y/Z$.
Choose an odd prime $p\mid r_0$, so $p\le r_0/2$. Modulo $p$,
$2z^{p-2}(1+K_2)=z$ and $2n^{p-2}=1$.
Thus the odd multiplier $2z^{p-2}$ sends $h$ to
$\one-\Ak_1f$ modulo $p$. At a uniform odd center the left
side vanishes except with probability at most $W_n(R)y/Z$,
whereas the right side equals one with probability at least
$1-n\rho$. This is impossible, so $x>2$.

If an odd prime $p$ divides $q$, then $p\le q/2$ and
$A\equiv B\equiv4\pmod p$. For $m=p$ the product of
$4H_m(z^2-4)$ and $P_+(z)$ is $(z^2-4)/2=K_2+(n-4)/2$
modulo $p$. Applying this multiplier with $I+J$ to $w$
gives at every clear even center
\[
 8Z H_m(n^2-4)\equiv(I+J)(v+(n-4)f/2)\pmod p.
\]
The right side equals two on $v=Jv=1$, an event of probability
at least $2T\rho-1\ge1/2$. It is zero or one on
$f=Jf=v=0$, an event of probability at least
$1-(T+2)\rho\ge1/F$, by integrality of $F$ and $Z$.
Both events have clear centers by \eqref{eq:clear}. This contradiction leaves only the case in which $q$ is a power of two.

\subsection{Uncovered Neighbors}
We need an odd center where the number of uncovered neighbors is small. The following estimates use only \eqref{eq:tiny} and hold for any $q$ and any radius $R$ in that hypothesis. Put $X=\Ak_1$, $h=\one-f-v$ on $H$, and
$r=Xh$, $d=r+Jr$ on the odd coset. We have
\begin{align}
 \E d&=2n(1-(T+1)\rho),\qquad
 \left|\E d-\frac{2C_0}{n}\right|\le\frac{200}{n},
 \qquad \E d\le20,\label{eq:rmean}\\
 \E d^2&\le16\E d+16Zy .\label{eq:rsecond}
\end{align}
Indeed, $8F\E d=2n(QC_0-xz_0-8Z+8(T+1)y)$ by
\eqref{eq:exp}. Subtract $8F(2C_0/n)$ and use
$0\le n^4-8F\le4n^3$, $0\le C_0\le9n$, $xz_0\le32n$
and \eqref{eq:rough}. For the second moment use
$\E r^2=\E[hX^2h]$. Where $h=1$, shell counting gives
\[
 X^2h=n^2-12\Ak_4 f
 =n^2-4Z+4w+4\beta Jf+4\gamma Jv\le8n+4|w|.
\]
Here $\beta Jf+\gamma Jv\le g$, and $n^2-4b\le8n$ follows
from $8b=2n^2+(n-u^2)^2-12n-2u^2+9$ and $u^2\le2n$.
Thus $\E r^2\le8\E r+4Zy$ by \eqref{eq:ww}, and
$d^2\le2r^2+2(Jr)^2$ gives \eqref{eq:rsecond}.

Let $\mathcal B$ denote the event $Xf=XJf=0$, so
$\Pr(\mathcal B^c)\le2n\rho\le6/n$. On $\mathcal B$,
$X\Ak_2=(n-1)X+3\Ak_3$ gives
$d=2n-3(\Ak_3f+\Ak_3Jf)$. In particular there is a clear
center in $\mathcal B$ with $d<50$, by \eqref{eq:clear},
\eqref{eq:rmean} and Markov's inequality.

\subsection{The Case of a Power of Two}
Suppose now that $q$ is a power of two. Then $q\ge10^8$,
$n\equiv2\pmod4$ and $c\equiv1\pmod4$. Put
$d_-=q/2-1$, $d_+=q/2+1$, $D=d_-d_+=q^2/4-1$.
These factors are odd and coprime. Each exact prime power
$m=p^a\Vert D$ divides one factor. For $a=1$ we have
$p-1\le R_\ast$. For $a>1$, $m$ is a proper divisor of
that factor. Indeed, if $a$ has an odd divisor greater than
one, factoring $p^a\pm1$ yields an odd factor greater than
one. For even $a$, $p^a+1\equiv2\pmod4$, and $p^a-1$
can be a power of two only for $p^{a/2}=3$ because the
two factors differ by two. Hence $3m\le d_+\le R_\ast$
when $a>1$.

Fix a clear odd center in $\mathcal B$. Since $AB=16D^2$
and $A+B=16+8D$, Lemma~\ref{lem:lift} gives
\[
 8 U_m(z)P_+(z)\equiv\lambda(z^3-16z)\pmod{p^L}.
\]
Indeed $p^L\mid\lambda D$. Applying $8U_m(z)(I+J)$ to
$w$ and using $z^3=(3n-2)z+6K_3$ yields
$16ZU_m(n)\equiv 6\lambda(\Ak_3f+\Ak_3Jf)\pmod{p^L}$.
Therefore
\begin{equation}\label{eq:dcongr}
 \lambda(2n-d)\equiv8Z U_m(n)\pmod{p^L} .
\end{equation}
We claim that
\begin{equation}\label{eq:tn}
 n(d+n-18)\equiv8\beta_*\pmod m,\qquad
 \beta_*=0\ \Longrightarrow\ d(d+n-18)\equiv0\pmod m .
\end{equation}
For $m\nmid n$ use
$8Z=n(3n-18-8D)+16D^2-8\beta_*$ and $nU_m(n)=\lambda$
in \eqref{eq:dcongr} to obtain
$\lambda(d+n-18)\equiv8\beta_* U_m(n)\pmod{p^L}$.
Multiply by $n$ for the first assertion and set $\beta_*=0$
for the second, in each case dividing by $\lambda$.

If $m\mid n$, \eqref{eq:dcongr} and $U_m(n)=0$ yield
$m\mid d$. To show $m\mid Z$, use the even polynomial
\[
 Q_m(z)=
 \begin{cases}
 (z^{p-1}-4^{p-1})/(z^2-16),&a=1,\\
 B_m(z)B_m(-z),&a>1 .
 \end{cases}
\]
It has degree at most $R_\ast-1$, is $p$-integral on
integers, and $Q_m(n)$ is a $p$-unit. For integral $z$,
$z^2(z^2-16)Q_m(z)\equiv0\pmod m$ by Fermat's theorem
when $a=1$ and by $m\mid z B_m(z)$ otherwise.
As $8P_+(z)\equiv z^2(z^2-16)\pmod m$,
applying $Q_m(z)(I+J)$ to $w$ at any even neighbor of the
center gives $2ZQ_m(n)\equiv0\pmod m$. The one-step shift
is allowed by the degree bound. Hence $m\mid Z$, and the
formula for $8Z$ proves \eqref{eq:tn}.
Since the center is common to all $m$, both congruences
hold modulo $D$.

\paragraph{Case $\beta_*=0$.}
We first show that some clear center in $\mathcal B$ has
$1\le d\le100$. If $g=\beta>\max(0,\gamma)$, then at any
clear odd center outside $\mathcal B$ we have $d=0$.
Indeed, at an adjacent codeword $w=0$ forces
$\beta Jf+\gamma Jv=g$ and hence $Jf=1$.
The same argument applies to the complementary center.
Both centers then have a codeword neighbor. Every even neighbor of either center is within distance two of the corresponding codeword, so $r=Jr=0$.
The only possible tie is $\eps=-1$, $c=-3$, since
$c\equiv1\pmod4$. In that case $C_0=6u^2-4u-40$ and
\eqref{eq:rmean} gives $\E d\ge11$.

If no such center existed, $100d\le d^2$ would hold except
on a set of probability at most $n^{-11}$ in the strict
case and $n^{-11}+6/n$ in the tie case. Since
$100d-d^2\le2500$, \eqref{eq:rsecond} would imply
\[
 84\E d\le16Zy+2500(n^{-11}+b_0),
 \qquad b_0=0\ \text{or}\ 6/n
\]
respectively. In the strict case, $F>(T+2)Z$ gives $\E d\ge2n/F$,
which contradicts this inequality since $F\le n^4$ and $Zy\le n^{-12}$.
In the tie case use $\E d\ge11$ instead. At the resulting center,
$D\mid d(d+n-18-4D)$ by \eqref{eq:tn}. But
\[
 0<|d+n-18-4D|=|d+2\eps q+c-13|<5q
\]
by $\eps c\ge-3$, $|c|\le2u+1$ and $1\le d\le100$.
This contradicts $D>500q$.

\paragraph{Case $\beta_*<0$.}
At a clear even center, for each $m=p^a\Vert(q/2+\eps)$
apply $4H_m(z^2-4)(I-J)$ to $w$. Writing $q_-=q+2\eps$,
we have
\[
 8P_-(z)-(z^2-4)^2=q_-^2(q_-^2-8-2z^2)\equiv0\pmod{p^L}.
\]
Since $m\mid q_-$, Lemma~\ref{lem:lift} gives $4H_m(z^2-4)P_-(z)\equiv\lambda(z^2-4)/2\pmod{p^L}$. The constant term vanishes under $I-J$. Cancelling $\lambda$ and combining over all $m$ gives
\[
 (I-J)(v+(n-4)f/2)\equiv0\pmod{q/2+\eps}.
\]
Choose a clear codeword, possible since $\rho\ge n^{-2}$.
There $v=0$ and $w=0$ implies $\beta Jf+\gamma Jv=g$.

If $\eps=-1$, we have $g=0$ and $\beta,\gamma<0$, so
$Jf=Jv=0$ and $d_-\mid n-4$. Since $n=(q-1)^2+c$,
$d_-\mid c-3$. The bounds $1\le c\le2q-1$ and
$c\equiv1\pmod4$ force $c=3+2d_-=q+1$.
Then $n\equiv8$ and $\beta_*\equiv3\pmod{d_+}$.
Equation~\eqref{eq:tn} gives $d\equiv13\pmod{d_+}$
at every clear center in $\mathcal B$. Thus
$\E d\ge13(1-n^{-11}-6/n)>12$, whereas
$C_0=(11u^2+2u-5)/2$ gives $\E d\le12$ by \eqref{eq:rmean}.

If $\eps=1$, then $g=\gamma>\max(0,\beta)$, so
$Jv=1$, $Jf=0$ and $d_+\mid n-6$. Since $n=(q+1)^2+c$,
$d_+\mid c-5$. The bounds $1-2q\le c\le-3$ and
$c\equiv1\pmod4$ force $c=5-4d_+=1-2q$.
Thus $n=q^2+2$ and $\beta_*=1-q^2$.
Reducing \eqref{eq:tn} modulo $D$ yields $D\mid6(d-8)$.
Choose a clear center in $\mathcal B$ with $d<50$. Then
$d=8$ since $D>1000$, contradicting $d\equiv2n\equiv0\pmod3$.

This proves \eqref{eq:radius} by $R_n-M=Vy/F$. For any
$\delta>0$ the binomial theorem gives
$W_n(R_\ast)\le n^{R_\ast/2}(1+n^{-1/2})^n
\le n^{R_\ast/2}e^{\sqrt n}$. Since $R_\ast\le\sqrt n/2+5$
and $F\le n^4$, it follows that
\[
 \gap\ge\frac{2^n}{n^{(1/4+\delta)\sqrt n}}
 \quad\text{if}\quad
 n\ge\max\{10^{20},e^{2/\delta},(44/\delta)^2\}.
\]
Indeed $2Fn^{14}W_n(R_\ast)\le
n^{\sqrt n/4+22}e^{\sqrt n}$ and the last two thresholds
absorb the factors $e^{\sqrt n}$ and $n^{22}$.
This proves \eqref{eq:unif}.

\section{A Density Estimate From Seven Lines}\label{sec:sieve}
The argument for \eqref{eq:unif} uses a radius of order $\sqrt n$.
We now show that a smaller radius suffices for most lengths.
Fix integers $X\ge10^{20}$ and $2\le R\le X^{1/8}$.
We give a test depending only on $n$ and $R$. The set $E(X,R)$
of even $n\in[X,2X]$ passing the test satisfies
$|E(X,R)|\ll X/(\log R)^7$, with an absolute implied constant.
Every even $n\in[X,2X]\setminus E(X,R)$ satisfies
\begin{equation}\label{eq:sieve}
 \gap>\frac{V}{F n^{14}W_n(R)}
 \ge\frac{2^n}{n^{R+18}}.
\end{equation}
Here $W_n(R)=\sum_{i=0}^R\binom ni$. The second bound follows from
$8F\le n^4$ and $W_n(R)\le\sum_{i=0}^R n^i\le 2n^R$.

\subsection{Seven Sets of Residues}
In \eqref{eq:params} select $\beta$ when $g=\beta$, then $\gamma$
if $g=\gamma$ and the first rule fails, and otherwise zero.
For each fixed sign $\eps$ and one of these three branches,
$8Z$ and $8\beta_*$ are polynomials in $(u,n)$, with
$\beta_*=\beta-g$ and $c=n-u^2$.
A length passes the test if for every prime $300<p\le R$ the
following three implications hold in $\F_p$.
\begin{align*}
 q\notin\{0,2,-2\},\quad n\in\{\pm(q-2),\pm(q+2)\}
 &\ \Longrightarrow\ 8Z=0,\\
 q=0 &\ \Longrightarrow\ 4Z=n^2-4,\\
 q\in\{2,-2\} &\ \Longrightarrow\
 n(d+n-18)=8\beta_* \text{ for some } 0\le d\le50 .
\end{align*}
In the last line $d$ is an integer reduced modulo $p$.
Passing all three tests leaves the length in the exceptional set.
A single failed implication certifies the strict gap.
For $R<307$ there are no primes in the test, so every even length in the interval belongs to $E(X,R)$.
To obtain the gap in \eqref{eq:sieve}, it suffices to show that
\[
 E_0(X,R)=\bigl\{n\in[X,2X]\cap 2\Z:
 n^{14}W_n(R)\bigl(VZ-F\Acode\bigr)\le V\bigr\}
 \subseteq E(X,R),
\]
since $VZ-F\Acode=F\gap$.

Take $n\in E_0(X,R)$ and an even code of size $\Acode$.
By \eqref{eq:wdef}, $yW_n(R)\le n^{-14}$, precisely the hypothesis
\eqref{eq:tiny} for this radius. As in Section~\ref{sec:unif}, there
is a clear even center with $v=Jv=1$ since $2T\rho-1\ge1/2$.
There is also a clear odd center in $\mathcal B$ with $0\le d\le50$,
by \eqref{eq:clear} and \eqref{eq:rmean}. For any prime $300<p\le R$,
reduction modulo $z^p-z$ gives degree at most $p-1$, so the
multipliers below may be applied at these centers.

Work in the $(u,n)$-plane over $\F_p$. First, $p\mid F$ implies
$p\mid Z$. Indeed $G(z)=1-P_+(z)^{p-1}$ satisfies $G P_+=0$
as a function on $\F_p$, and $G(n)=1$ if $p\mid F$.
At a clear even center $(I+J)G$ applied to $w$ then gives
$0=2Z$ modulo $p$. Hence we may exclude all points on the four
lines $n=\pm(q-2),\pm(q+2)$ except where $8Z=0$. On each line
$8Z$ is monic quartic in $u$, as follows from the formula for
$8b$ in Proposition~\ref{prop:opt} and the three choices of $g$.
For disjointness also omit the three vertical coordinates
$q=0,\pm2$ from each sloping line. These contain every intersection
of two nonparallel sloping lines.

Second, suppose $q=0$ in $\F_p$. Taking $H_p(t)=t^{p-2}$ over $\F_p$, we have
$4H_p(z^2-4)P_+(z)=(z^2-4)/2$ as functions on $\F_p$.
Apply the local multiplier identity of Section~\ref{sec:unif} with the plus sign at the clear even center where $v=Jv=1$. This gives $4Z H_p(n^2-4)=1$, hence $4Z=n^2-4$.
The polynomial $8Z-2(n^2-4)$ is monic quadratic in $n$ on this vertical line, leaving at most two possible residues.

Third, suppose $q=\pm2$ in $\F_p$. Here $AB=0$ and $A+B=16$.
If $n\ne0$ in $\F_p$, then $8z^{p-2}P_+(z)=z^3-16z$ as functions on $\F_p$. At the clear odd center in $\mathcal B$, the terms linear in $z$ vanish. Using $z^3=(3n-2)z+6K_3$ and the formula for $d$ gives
\[
 16Z/n=6(\Ak_3 f+\Ak_3 Jf)=2(2n-d).
\]
Substitution of $8Z=3n^2-18n-8\beta_*$ gives the third implication directly, without assuming that $q$ is a power of two.
If $n=0$ in $\F_p$, then $F=0$ and hence $Z=0$ by the multiplier $G$,
which applies even when $q=\pm2$. Equation~\eqref{eq:expandZ} gives $8\beta_*=0$ in this case.
Thus in both cases
\[
 n(d+n-18)-8\beta_*=0\quad\text{in }\F_p
 \qquad\text{for some }d\in\{0,\ldots,50\}.
\]
This is a monic quadratic in $n$ for fixed $u,d$, leaving at most
$102$ possible residues on each of the two lines.

Thus $E_0(X,R)\subseteq E(X,R)$. The excluded residues on the
seven lines form disjoint sets. Their union has proportion
$\theta_p$ in $\F_p^2$ satisfying
\[
 \frac7p-\frac{245}{p^2}\le\theta_p\le\frac7p,
 \qquad 4(4+3)+2+2\cdot102=234<245.
\]

\subsection{Elementary Second-Moment Sieve}
Fix one sign $\eps$ and one branch for $g$. Use the corresponding polynomials on the entire residue plane, even at points outside that branch. Let $b_p$ indicate the excluded residues and put
$v_p=(\theta_p-b_p)/(1-\theta_p)$ and
$\omega_p=\theta_p/(1-\theta_p)$. Over a complete residue system
$\E v_p=0$ and $\E v_p^2=\omega_p$. Extend $v_p$ and $\omega_p$
multiplicatively to squarefree integers composed of primes greater
than $300$, giving both functions value one at $1$. Sum over
these integers to form
\[
 S=\sum_{d\le R}v_d,\qquad G=\sum_{d\le R}\omega_d .
\]
Any point avoiding all exclusions has $S=G$.

In the coordinates $(u,t)$ with $t=n-(u-1)^2$, the change
$(u,t)\mapsto(u,t+(u-1)^2)$ is bijective modulo each positive
integer. Since $0<t\le4u$ and $u\le\sqrt{2X}+1$, the points
lie in a rectangle of side lengths $O(\sqrt X)$. We may sum $S^2$ over this entire rectangle, ignoring the branch
restrictions, since each summand is nonnegative. On complete squares of side $\ell=\operatorname{lcm}(d,e)$
the mean of $v_dv_e$ equals $\one_{\{d=e\}}\omega_d$ by the
Chinese remainder theorem. The remaining $O(\ell\sqrt X+\ell^2)$
points contribute at most that order since $|v_dv_e|\le1$. Hence
\[
 \sum_{\rm rectangle}S^2
 =O(XG+R^4\sqrt X+R^6)=O(XG).
\]
Here $R\le X^{1/8}$ and $G\ge1$.

To see $G\gg(\log R)^7$, put $z=R^{1/28}$ and let $D$ be the
product of primes $300<p\le z$ selected independently with
probability $\theta_p$. Counting prime factors of $\lfloor z\rfloor!$
gives $\sum_{p\le z}(\log p)/p\le2\log z$, since
$\lfloor z/p\rfloor\ge z/(2p)$. Thus
$\E\log D\le14\log z=(\log R)/2$ and $\Pr(D\le R)\ge 1/2$.
For a squarefree $d$ supported on these primes,
$\Pr(D=d)=\omega_d/\prod_{300<p\le z}(1+\omega_p)$. Accordingly
\begin{align*}
 G&\ge\tfrac12\prod_{300<p\le z}(1+\omega_p)\\
 &\gg\prod_{p\le z}(1-1/p)^{-7}
 \ge\left(\sum_{a\le z}1/a\right)^7.
\end{align*}
The comparison follows since each local ratio is $1+O(1/p^2)$
apart from finitely many primes. Dividing the second moment by
$G^2$ and summing over the six sign and branch choices proves
$|E(X,R)|\ll X/(\log R)^7$.

For $R=\lfloor X^{1/10}\rfloor$ let $E_X=E(X,R)$.
Since $\log R\ge(\log X)/20$, the count above and \eqref{eq:sieve}
give \eqref{eq:dense}. Alternatively, taking
$R=\lfloor\log X\rfloor$ gives a lower bound of $2^{n-O((\log n)^2)}$
on a set of relative density one, by summing over dyadic intervals.
This completes the proof of Theorem~\ref{thm:main}.

\paragraph{Example with one prime.}
Take $p=307$, $R=p$ and $X=n$. For any even $n\ge10^{20}$
with $u\equiv0$ and $n\equiv-3\pmod{307}$ we have
$q\equiv\pm1$ and $8Z\equiv72$ by \eqref{eq:params}.
Thus $n\equiv\pm(q-2)$ or $\pm(q+2)$, and the first implication
fails. Equation~\eqref{eq:sieve} gives $\gap>2^n/n^{325}$.
For instance, take $n=u^2+611$ with $u$ any sufficiently
large odd multiple of $307$. Then $611\le 2u+1$, so $u$ is the
parameter in \eqref{eq:params}. One explicit choice is $u=307^5$, since
$611=2\cdot307-3$ and $307^{10}>10^{20}$.

\section{Short Codes and Explicit Certificates}\label{sec:short}
We return to the fixed-size inequalities of Section~\ref{sec:strict} to prove Theorem~\ref{thm:records}. At lengths 24 and 28 we combine a quadratic inequality for $w,Jw$ with \eqref{eq:charge}. At length 26 we apply \eqref{eq:general} directly to two unions of cosets. For each length we exclude the size $M$ one above the asserted bound. Any larger code would contain a subcode of size $M$ with the same distance guarantee. A binary mask $r$ represents the row whose coordinate $i$ is bit $i-1$ of $r$, starting from the least significant bit. A list of columns uses the same convention for its row indices. We identify a row span with its image modulo the all-one word. The data below specify every coefficient needed to check the inequalities. Each subspace used in \eqref{eq:charge} here has at most 512 words.

\subsection{Unions of Triples at Length 24}
Let $M=24097$. Here $(b,\alpha,\gamma,\beta)=(103,19,-5,-5)$, $Z=103$, $F=35840$ and $T=276$. Set
\[
 h=1-(I+J)(f+v),\qquad R=554\rho-1 .
\]
Thus $h\in\{-1,0,1\}$, $\E h=-R$, and $w\equiv Jw\equiv h\pmod3$. For integers $x,z$ in this residue class,
\begin{equation}
 4(x^2+z^2)+2xz+2h(x+z)\ge14h^2 . \label{eq:24pair}
\end{equation}
For $h=0$ this is positive semidefiniteness. For $h=1$ the left side is at least $3(x^2+z^2)-2(|x|+|z|)$, so it suffices to test $x,z\in\{1,-2\}$. The values at $(1,1),(1,-2),(-2,-2)$ are $14,14,32$, respectively. The case $h=-1$ follows by negation. Hence
\begin{equation}
 7\E h^2\le4\E w^2+\E[wJw]+2\E[wh]. \label{eq:24b}
\end{equation}

To lower bound the left side, expand
$\E h^2=-R+2\E[(f+v)J(f+v)]$. Using \eqref{eq:k4},
\begin{align*}
 J(I+\Ak_2)^2
 &=2JP+71J+8J\Ak_2+10(I+\Ak_2).
\end{align*}
The last three terms have nonnegative coefficients. Moreover
$\E[fJPf]\ge F\rho^2-\rho y=\rho(b-2y)$ by \eqref{eq:budget}, and $\E[fv]=0$. Thus
\[
 \E h^2\ge-R+4\rho(b+5-2y).
\]
In the right side of \eqref{eq:24b} the constant terms are $5y^2-2Ry$. The other terms are $\sum_{j>0}L_jP_j\pi_j$ with
\[
 L_j=(4+\eta_j)P_j+2(1+\eta_j)(1+s_j).
\]
Let $\Lambda=\max_{j>0}L_j=81396$ and $D_j=m_jP_j(\Lambda-L_j)$ for $j>0$. The spectral sum is bounded above by $\Lambda\rho y-\mathcal L_M(D;\lambda)/V^2$ using \eqref{eq:budget} and \eqref{eq:charge}.

Partition the coordinates into eight triples. Unions of an even number of triples, modulo complementation, give a six-dimensional space with $W_6=28$, $W_{12}=35$ and all other positive levels empty. The only multiplier is
\[
 \lambda=\min(D_6/28,D_{12}/35)=399535185920 .
\]
Here $r_W=33$ and $\mathcal L_M=447127184769024$. The lower estimate for the left side of \eqref{eq:24b} exceeds the upper estimate for the right side by
\[
 \frac{541498101}{8589934592}>0 .
\]
This excludes $M$.

\subsection{Two Nonlinear Integer Kernels at Length 26}
Take $M=84237$ and $V=2^{25}$. At this length \eqref{eq:params} gives
$(b,\alpha,\gamma,\beta)=(125,22,5,10)$. We modify the eigenvalues of \eqref{eq:P} on the odd levels only, setting
\[
 B_j=P_j+\mathbf1_{\{j\ \mathrm{odd}\}}
 \big[10+2.017(1+s_j)+0.027K_4(j)\big].
\]
All decimals are exact rational numbers. The operator with spectrum $B_j$ has coefficients $131.0085$, $23.0085$, $3.0135$, $-0.0135$, $3.9915$, $3.9915$ at distances $0,2,4,22,24,26$ respectively, and zero elsewhere. Thus $B_0=53760$ and, by \eqref{eq:matching},
\begin{equation}
 \sum_{j>0}m_jB_jY_j\le M(135V-53760M). \label{eq:26up}
\end{equation}

Let $H_{12}$ be a sign matrix of order 12 with first row and first column all positive. Index the core rows and columns in the natural order $0,1,\ldots,10$ after the initial row and column. The entry $(i,j)$ of the core is positive exactly when $(i-j)\bmod 11\in\{1,3,4,5,9\}$. The 12 rows are mutually orthogonal, since each nonzero residue modulo 11 occurs twice among ordered differences of distinct members of this five-element set. Convert negative entries to ones and positive entries to zeros. The first row gives the zero mask $R_0$. For $0\le i,j\le10$, bit $j+1$ of $R_{i+1}$ comes from core entry $(i,j)$, and bit zero is zero. Put $(a_1,b_1)=(15,4080)$ and $(a_2,b_2)=(867,867)$. With $[a]_i$ denoting bit $i$ (bit zero is the least significant), form $S_k$ for $k=1,2$ by taking both masks below for every $i$.
\[
 R_i\oplus4095[a_k]_i,\qquad
 R_i\oplus7\oplus4095[b_k]_i .
\]
Here $\oplus$ is bitwise addition modulo two and multiplication by 4095 is ordinary scalar multiplication. For each fixed $k$ the two displayed expressions each give twelve distinct words, and the two sets have opposite weight parities.
The kernel $\phi_k$ indicates that the first 12 coordinates belong to $S_k$. Its mean is $3/512$. Writing $K_j^{(12)}$ for the length-12 Krawtchouk polynomial and $d_H$ for Hamming distance, put for $0\le j\le12$
\[
 W_j^{(k)}=\frac1{64}\sum_{x,y\in S_k}K_j^{(12)}(d_H(x,y)).
\]
A character supported on these coordinates has kernel transform $(V/4096)\sum_{x\in S_k}(-1)^{\xi\cdot x}$, and the remaining transforms vanish. No two such supports are complements. Each pattern has $2^{26-12-1}=V/4096$ extensions to $H$. Thus $\widehat\phi_k(0)=3V/512$ and the residue in \eqref{eq:general} equals $(V/512)(3M\bmod 512)$. Averaging \eqref{eq:general} over positions and dividing by $(V/512)^2$ gives
\begin{equation}
 \sum_{j>0}W_j^{(k)}Y_j\ge r(512-r),\qquad
 r=3M\bmod512 . \label{eq:had}
\end{equation}
Here $r=295$ and $W_{13}^{(k)}=0$. The positive-level weights through 12 are
\begin{align*}
 W^{(1)}&=(1,0,80,234,322,264,272,261,85,0,8,0),\\
 W^{(2)}&=(9,0,48,234,378,264,216,261,117,0,0,0).
\end{align*}
Multiply these two inequalities by $511000$ and $49200$, respectively. Add the four instances of \eqref{eq:W} with their multipliers from Table~\ref{tab:26}. The residues $r_W$ are $269$ in dimension nine and $13$ in dimension five. If $C_j$ denotes the resulting coefficient of $Y_j$, then $C_j\le m_j B_j$ at each positive level. Since $M$ is odd, add $\sum_{j>0}(m_jB_j-C_j)$ to the combined lower bound by $Y_j\ge1$. The result exceeds the right side of \eqref{eq:26up} by $35460155584/125$, giving the contradiction.
\begin{table}[!htbp]
\caption{Row masks and multipliers for length 26. In the first row $G=(3,5,24,40,192,320,1536,2560)$.}
\label{tab:26}
\centering\small
\begin{tabular}{@{}rrl@{}}\toprule
$k_W$ & $\lambda_W$ & Row masks\\\midrule
9 & 728000 & $G,33550336$\\
5 & 36200000 & $21845,26214,30840,32640,1015808$\\
5 & 30100000 & $287,615,1197,2262,33550336$\\
5 & 28200000 & $543,1127,2473,4562,33546368$\\\bottomrule
\end{tabular}
\end{table}

\subsection{A Quadratic Inequality and Three Subspaces at Length 28}
Take $M=291231$. Now $(b,\alpha,\gamma,\beta)=(150,25,-5,-15)$, $Z=150$, $T=378$, $F=69120$. Put $h=v+Jv$. The two residuals $w,Jw$ are congruent to $-h$ modulo three. For any such pair $x,z$,
\begin{align}
 29(x^2+z^2)+12xz+17(2h-3)(x+z)
 \ge104\mathbf1_{\{h>0\}}. \label{eq:28pair}
\end{align}
The quadratic part is at least $23(x^2+z^2)$. If $h=0$, each coordinate $t$ is a multiple of three and $23t^2-51|t|\ge0$. Negating both coordinates reduces $h=2$ to $h=1$. For $h=1$, each coordinate contributes at least $23t^2-17|t|\ge0$ to this lower estimate, and at least $300$ if $|t|\ge4$. The remaining possibilities are $t=-1,2$. The left side at $(-1,-1),(-1,2),(2,2)$ is $104,104,212$, respectively.

Substitute $x=w$, $z=Jw$ and average. Since $\mathbf1_{\{h>0\}}=h-vJv$, a necessary condition is
\[
 0\le29\E w^2+6\E[wJw]+17\E[(2h-3)w]+52\E[vJv]-104T\rho .
\]
Write $X_0=\E[fJf]$ and $X_2=\E[fJv]$. Equation \eqref{eq:k4} and \eqref{eq:P} give
\begin{align*}
 \E[vJv]={}&2\rho(b-\beta-y)+(T-2b)X_0\\
 &+(2n-4-2\alpha)X_2+2\sum_{j>0}\eta_jP_j\pi_j .
\end{align*}
Keeping $X_0,X_2$ separate, the remaining nonconstant spectral terms in the necessary condition sum to $\sum_{j>0}L_jP_j\pi_j$, where
\begin{align*}
 L_j&=(29+6\eta_j)P_j-34(1+\eta_j)s_j+104\eta_j,\\
 \Lambda&=\max_{j>0}L_j=1236376,\quad D_j=m_jP_j(\Lambda-L_j).
\end{align*}
Since $\sum_{j>0}P_j\pi_j=\rho y+\beta X_0+\gamma X_2$, writing $L_j=\Lambda-(\Lambda-L_j)$ leaves coefficients $52(T-2b)+\Lambda\beta$ and $52(2n-4-2\alpha)+\Lambda\gamma$ on $X_0,X_2$. Both are negative. Dropping them and applying \eqref{eq:charge} gives
\begin{align}
 \mathcal L_M(D;\lambda)&\le V^2(U+\Lambda\rho y),\label{eq:28last}\\
 U&=35y^2+17(4T\rho-3)y+104\rho(b-\beta-y-T).\notag
\end{align}
Table~\ref{tab:28} gives three spaces, this time by their generator columns. Their level weights are listed to make the coefficient checks transparent. Substitution gives $\mathcal L_M=135439200074772480$. This exceeds the right side of \eqref{eq:28last} by $1073541424152576$, proving Theorem~\ref{thm:records}.

\begin{table}[!htbp]
\caption{Length 28. The generator columns are written in decimal and padded with zero columns to length 28. Multipliers are in units of $29\cdot10^9$.}
\label{tab:28}
\centering\small
\begin{tabular}{@{}rrrl@{}}\toprule
Space & $k_W$ & Units & Nonzero columns\\\midrule
1 &6 &2800& $5,55,44,18,13,51,48,32,30,26,43,17,21,29$\\
2 &6 &330& $25,33,55,21,39,40,35,61,52,28,58,9,16,29$\\
3 &7 &300& $41,5,118,40,119,114,42,107,60,14,21,120,67$\\\bottomrule
\end{tabular}
\par\medskip
\begin{tabular}{@{}crrrrrrrr@{}}\toprule
Space & $W_3$&$W_4$&$W_5$&$W_6$&$W_7$&$W_8$&$W_9$&$W_{14}$\\\midrule
1&0&0&12&15&8&15&12&1\\
2&2&6&2&8&14&17&14&0\\
3&4&18&12&24&28&21&20&0\\\bottomrule
\end{tabular}
\end{table}

\section{Comparison With Existing Bounds}\label{sec:compare}
We distinguish two comparisons. At lengths 18 through 28 we compare with the best upper bounds in the cited sources. Over the longer range $18\le n\le324$ we compare specified methods on the same inputs. The latter comparison does not establish priority over all published bounds.

\subsection{Reported Bounds for Short Codes}
Table~\ref{tab:record} uses the cited versions available on December 21, 2026. The columns labeled CZL and TY report \cite[Table~1]{czl} and \cite[Table~I]{ty}, respectively. The latter table takes Brouwer's list as its baseline. For the three lengths in Theorem~\ref{thm:records}, the earlier preprint \cite{czl} gives smaller numbers. At length 22 the further improvement to 6938 is from \cite{fr}. We quote the earlier bounds as reported.

\begin{table}[!htbp]
\caption{Bounds for $A_2(n,6)=A_2(n-1,5)$. The Brouwer columns give lower and upper bounds. Prior is the smallest upper bound found in the cited sources. The column headed This work uses \eqref{eq:main} at $18,20,22$ and Theorem~\ref{thm:records} at $24,26,28$. Bold entries improve on Prior. A dash denotes no separate entry or no decrease.}
\label{tab:record}
\centering\small
\setlength{\tabcolsep}{2pt}
\begin{tabular*}{\textwidth}{@{\extracolsep{\fill}}rrrrrrrrrrr@{}}
\toprule
\multicolumn{2}{c}{Length}&\multicolumn{2}{c}{Brouwer}&\multicolumn{3}{c}{Prior upper bounds}&\multicolumn{2}{c}{LP upper bounds}&\multicolumn{2}{c}{Our bounds}\\
\cmidrule(r){1-2}\cmidrule(lr){3-4}\cmidrule(lr){5-7}\cmidrule(lr){8-9}\cmidrule(l){10-11}
$n$&$n-1$&LB&UB&CZL&TY&Prior&$\lfloor\LP(n,6)\rfloor$&$\lfloor R_n\rfloor$&This work&Decrease\\
\midrule
18&17&512&673&672&---&672&682&682&681&---\\
20&19&2048&2279&---&---&2279&2373&2373&2372&---\\
22&21&4096&6941&6939&---&6938&7723&6943&6942&---\\
24&23&16384&24106&24102&24105&24102&24107&24107&\textbf{24096}&6\\
26&25&40960&84260&84243&84257&84243&93622&84260&\textbf{84236}&7\\
28&27&139264&291269&291265&291268&291265&291271&291271&\textbf{291230}&35\\
\bottomrule
\end{tabular*}
\end{table}

At lengths $24,26,28$, Theorem~\ref{thm:records} lowers the bounds in \cite{br} by $10,24,39$ and those in \cite{ty} by $9,21,38$, respectively. Against the strongest bounds in the cited sources \cite{czl}, the decreases are $6,7,35$. The equivalent distance-five statements give the same three improvements. None closes the gap to the lower bound. At lengths $18,20,22$, \eqref{eq:main} improves the LP bound but remains above the best cited upper bound.

\subsection{Comparison Across 154 Lengths}\label{sec:finitecomp}
The two Johnson comparisons and the local packing argument below use the same recursive constant-weight bounds. Put
\begin{align*}
 L_m&=\left\lfloor\frac m4\left\lfloor\frac{m-1}3\right\rfloor\right\rfloor,\quad
 D_5=\left\lfloor\frac{(n-1)L_{n-2}}5\right\rfloor,\\
 U&=\lfloor nD_5/6\rfloor .
\end{align*}
These bound the sizes of distance-six constant-weight codes with parameters $(m,4)$, $(n-1,5)$ and $(n,6)$, where the second parameter here is weight. Indeed, fixing a coordinate used in a block and deleting it reduces both length and weight by one. Counting incidences gives the indicated recursion, starting from disjoint triples.
We evaluate the Johnson and improved Johnson bounds \cite[eqs.~(2), (3)]{mel07} as
\begin{align*}
 J_5&=\left\lfloor\frac{V}{1+T+(\binom{n-1}3-10D_5)/\lfloor(n-1)/3\rfloor}\right\rfloor,\\
 J_6&=\left\lfloor\frac{V}{1+T+(\binom n4-15U)/L_n}\right\rfloor .
\end{align*}
To see the second formula, work in $H$. The disjoint balls of radius two have size $1+T$. Of the $\binom n4$ vertices at distance four from a given word, at most $15U$ are covered, each by a word at distance six from it. Each uncovered vertex occurs in at most $L_n$ such counts. For the first formula, puncture to length $n-1$ and distance five. The balls still have size $1+T$. At most $10D_5$ of the $\binom{n-1}3$ vertices at distance three from a word are covered. Each uncovered vertex is counted at most $\lfloor(n-1)/3\rfloor$ times, since the corresponding triples are disjoint.

For $18\le n\le64$, $J_6^{\rm tab}$ uses the constant-weight bounds of \cite{cw} in the denominator of $J_6$. The following changes specify all the inputs. Decrease $L_n$ by one for $n=22,34,46,58$. Independently, replace $U$ at $n=18,24,30,36,48,54,60$ by $183,680,1820,3864,12856,21069,32330$, respectively. These changes apply only to $J_6^{\rm tab}$.

Let $I_n$ denote the minimum obtained from \eqref{eq:triple} with \eqref{eq:Wpoly}, \eqref{eq:proj}, \eqref{eq:oddmod} with \eqref{eq:polymod} for primes through 23, \eqref{eq:local3}, and the three short certificates. We round down each upper bound and include $\lfloor R_n\rfloor$ throughout. Appendix~\ref{app:finite} specifies the search ranges. On the 154 even lengths from 18 through 324 the following counts result.
\begin{itemize}
\item Equation \eqref{eq:matching} alone lowers the rounded LP optimum 73 times. The optima of the unaugmented LP are proved in Appendix~\ref{app:plain}.
\item The triple construction, residual projection, prime kernels, and modulo-three test separately lower $\lfloor R_n\rfloor$ at 131, 137, 132, and 54 lengths. Their union covers every length.
\item At 144 lengths we have $I_n<\min(J_5,J_6)$. The ten exceptions are $38$, $64$, $68$, $98$, $140$, $148$, $194$, $256$, $260$, and $322$. For $18\le n\le64$ the only exceptions to $I_n<J_6^{\rm tab}$ are 38 and 64.
\end{itemize}

\subsection{Density of Improvements over Both Johnson Bounds}
On the preceding 154 lengths, replacing $I_n$ by the simpler bound $\lfloor R_n\rfloor-1$ gives exactly the same ten exceptions. We now determine the limiting frequency of improvement for this simpler bound.
The relative position within the interval $(u-1)^2<n\le(u+1)^2$ and the residue of $n$ modulo three determine which bound is stronger away from a small transition region.

\begin{proposition}\label{prop:johnson}
Among even lengths, the set on which
$\lfloor R_n\rfloor-1<\min(J_5,J_6)$ has relative density
\[
 \frac{4+\sqrt{14}+\sqrt{12}}{12}=0.933813\ldots .
\]
Here $J_5,J_6$ use the nested floors above. More precisely, let $\Delta$
denote the displayed density and $J(N)$ the number of successes among
even lengths $18\le n\le2N$. There is an absolute $C_J>0$ such that
\[
 |J(N)-\Delta N|\le C_J\lfloor\sqrt N\rfloor\qquad(N\ge1).
\]
\end{proposition}
\begin{proof}
Let $r=n\bmod3$ and $v_0=|c|/u$. The respective denominators before rounding in $J_5,J_6$ both equal
$T+rn/2+O(1)$. In fact,
\begin{align*}
 D_5&=(n-1)(n-2)(n-3-r)/60+O(n),\\
 U&=n(n-1)(n-2)(n-3-r)/360+O(n^2),
\end{align*}
and $L_n=n^2/12+O(n)$. On the other hand, \eqref{eq:exp} and $8Z=2n^2+O(n)$ give
\begin{align*}
 F/Z&=T+C_0/2+O(1)=T+n\Phi+O(\sqrt n),\\
 \Phi&=
 \begin{cases}
 (2-v_0)(6+v_0)/4,&\beta_*=0,\\
 3-v_0^2/4,&\beta_*<0 .
 \end{cases}
\end{align*}
For the first branch this uses $xz_0=(2-v_0)(6+v_0)u^2+O(u)$, with $x,z_0$ from \eqref{eq:exp}. All estimates are uniform. Outside $|\Phi-r/2|\le C/\sqrt n$ for a sufficiently large constant $C$, the inequality of the proposition holds precisely when $\Phi>r/2$. Indeed the unrounded bounds then differ by at least a constant times $V\sqrt n/n^4$, which tends to infinity.

For each fixed odd $u$, the two signs $\eps$ prescribe two residue classes of $c$ modulo four. By \eqref{eq:params}, $\beta_*=0$ exactly when $\eps=1$ and $c\ge-1$, or $\eps=-1$ and $c\le-3$. Within either class, $\beta_*=0$ and $\beta_*<0$ each occupy an interval of length $2u+O(1)$, one on each side of zero up to $O(1)$ points. Prescribing $r$ further selects one class modulo twelve. Consequently each of the two branches for $\beta_*$ has limiting proportion $1/2$, and within each branch $r$ is uniform on $\{0,1,2\}$ and $v_0$ is independently uniform on $[0,2]$ in the limit. The ambiguous strip contains $O(1)$ choices per $u$, since the first expression for $\Phi$ has derivative at most $-1$ and the second stays above $r/2$. The possible endpoint $c=2u+1$ contributes at most one further point per $u$.

The branch $\beta_*<0$ always passes the limiting test. The branch $\beta_*=0$ passes for $v_0<\sqrt{16-2r}-2$. The residue counts in each complete interval differ from their
lengths divided by the modulus by $O(1)$. There are $O(\sqrt N)$
intervals up to $2N$, so together with the transition strip and the
incomplete interval they give the asserted error. The density is
\[
 \frac12+\frac1{12}\sum_{r=0}^2(\sqrt{16-2r}-2)
 =\frac{4+\sqrt{14}+\sqrt{12}}{12}.\qedhere
\]
\end{proof}

\subsection{Local Packing in the Outermost Shells}\label{sec:outer}
The ten exceptions in Section~\ref{sec:finitecomp} motivate a different use of the dual polynomial. We now retain three distances near the complement of a codeword and use the recursive bounds $L_m,U$ of that section. For a nonempty even-weight code, put $h=x_n$, $l=x_{n-2}$, $t=x_{n-4}$ and $S=F\rho$.
Besides nonnegativity of $h,l,t$ and $h+l\le1$, we have
\[
 t\le(1-h-l)L_n+lL_{n-2}.
\]
Indeed, for each word the sets of missing coordinates of its distance-$(n-4)$ neighbors form a constant-weight-four code. There are no such sets if the complement is present. If a distance-$(n-2)$ neighbor is present, all sets avoid its two missing coordinates.

For $p_j=\pi_j/\rho$ we have $p_0=\rho$ and $x_i=\sum_j p_jK_i(j)$ for even $i$, by Parseval. Write $P'$ and $J'$ for the expectations of $P_j$ and $\eta_jP_j$ under this distribution. Then
\[
 P'=b+\beta h+\gamma l,\qquad J'=\beta+bh+\alpha l+3t .
\]
Summing over odd and even levels separately gives $P'\ge J'$ and $P'+J'\ge2S$, since the constant level contributes $2S$ to the sum. To incorporate the next spectral moment, define
\begin{align*}
 K={}&\alpha T+\gamma(Th+(2n-4)l+6t)+\beta l+45U,\\
 K'={}&\gamma T+\alpha Th+[b+(2n-4)\alpha+3\tbinom{n-2}2]l\\
 &+[6\alpha+12(n-4)]t .
\end{align*}
The expectation of $s_jP_j$ is $K-45(U-x_6)\le K$, and that of $s_j\eta_jP_j$ is $K'+45x_{n-6}$. These identities follow from \eqref{eq:k4} and
\[
 \Ak_2\Ak_4=\tbinom{n-2}2\Ak_2+4(n-4)\Ak_4+15\Ak_6
\]
by counting the intersection of a pair and a four-set. Both $x_6$ and $x_{n-6}$ are at most $U$, using supports and missing coordinates, respectively.

Put $a_\pm=-\min_{\eta_j=\pm1}s_j$. Since $s_j=((n-2j)^2-n)/2$,
$(a_+,a_-)=(n/2,n/2-2)$ when $4\mid n$, with the entries exchanged
otherwise. Nonnegativity of $(1\pm\eta_j)(s_j+a_\pm)P_j$ first gives
\[
 45x_{n-6}\le K-K'+a_-(P'-J')
\]
from the minus sign. Retaining the constant level for the plus sign yields
\[
 2S(T+a_+)\le K+K'+a_+(P'+J')+w'
\]
for each $w'\in\{45U,K-K'+a_-(P'-J')\}$. These two choices eliminate $x_{n-6}$.

\paragraph{The four-variable linear program.}
Set $D=2(T+a_+)S-K-K'-a_+(P'+J')$. The nine inequalities above are $r_i\le0$ for $1\le i\le9$, where
\begin{align*}
 (r_1,r_2,r_3,r_4)&=(h+l-1,-h,-l,-t),\\
 r_5&=t-(1-h-l)L_n-lL_{n-2},\\
 (r_6,r_7)&=(J'-P',2S-P'-J'),\\
 (r_8,r_9)&=(D-45U,D-K+K'-a_-(P'-J')) .
\end{align*}
The first five constraints describe local packing. The next two come from the odd and even levels, respectively. The last two use the additional moment involving $s_j$. Define
\[
 B_n=\left\lfloor\frac{V}{F}
  \max\{S:(h,l,t,S)\in\mathbb R^4,\ r_i\le0\ (1\le i\le9)\}
 \right\rfloor .
\]
Every nonempty code gives a feasible point with $S=F|C|/V$ after the parity reduction. Proposition~\ref{prop:outer} proves attainment and identifies all strict
improvements over $\lfloor R_n\rfloor$ in the tested interval.
In particular,
\[
 B_{36}=48\,152\,788,\qquad B_{62}=1\,133\,420\,462\,135\,044.
\]
Each upper bound follows from four of the first seven rows by \eqref{eq:shortdual}.

\paragraph{Combining the bounds.}
For $18\le n\le324$, $B_n<I_n$ precisely at the 21 lengths in \eqref{eq:outerlist}. At the other 133 lengths, $I_n<B_n=\lfloor R_n\rfloor$. Taking the smaller bound resolves eight of the ten exceptions in Section~\ref{sec:finitecomp}. Only $64$ and $256$ remain, and at both lengths $\min(I_n,B_n)=J_6$. In the separate comparison with $J_6^{\rm tab}$ through length 64, we obtain a strict improvement at every length except 64, where the two bounds agree.

Appendix~\ref{app:pair} uses the states at a vertex and its complement to sharpen the residual inequality. The resulting bound $U_n$ of Proposition~\ref{prop:pair} applies at six lengths. At $n=32,50,54,58$ it lowers $\min(I_n,B_n)$ by $40$, $951\,299$, $9\,109\,111$ and $22\,360\,573$, respectively. At $36$ and $62$, $B_n$ is smaller. Table~\ref{tab:long} gives the combined bounds through length 64.

\begin{table}[p]
\caption{Upper bounds on $A_2(n,6)$ for even $30\le n\le64$. In panel (b), the last column gives the smaller of $I_n$ and $B_n$, further reduced where applicable by Proposition~\ref{prop:pair}.}
\label{tab:long}
\centering\small
\renewcommand{\arraystretch}{1.02}
\textbf{(a) Linear programming and Johnson bounds}\par\smallskip
\begin{tabular*}{.94\linewidth}{@{\extracolsep{\fill}}rrrr@{}}
\toprule
$n$ & $\lfloor\LP(n,6)\rfloor$ & $\lfloor R_n\rfloor$ & $J_6^{\rm tab}$ \\
\midrule
30 & 1161983 & 1098508 & 1226945 \\
32 & 3710516 & 3710516 & 4039945 \\
34 & 14708391 & 14540253 & 14854774 \\
36 & 48806446 & 48806446 & 53641374 \\
38 & 195225786 & 195225786 & 185352600 \\
40 & 638099097 & 625445574 & 686996595 \\
\addlinespace[3pt]
42 & 2367738381 & 2367738381 & 2551071062 \\
44 & 8575250943 & 8164108774 & 8853063057 \\
46 & 30206363400 & 30206363400 & 33249485370 \\
48 & 117530213958 & 109841321456 & 123598496799 \\
50 & 410484341036 & 410484341036 & 441529375232 \\
52 & 1634296580056 & 1545979985721 & 1665532406571 \\
\addlinespace[3pt]
54 & 5686363165871 & 5686363165871 & 6285803273366 \\
56 & 22699594896020 & 21952642414399 & 22530738733159 \\
58 & 79921062391826 & 79921062391826 & 85649627215194 \\
60 & 319465543291695 & 314043833097991 & 323777766754317 \\
62 & 1136008180085124 & 1136008180085124 & 1180667183417150 \\
64 & 4543533023081170 & 4521260802379792 & 4503599627370496 \\
\bottomrule
\end{tabular*}

\medskip
\textbf{(b) Integer kernels and local packing}\par\smallskip
\begin{tabular*}{.94\linewidth}{@{\extracolsep{\fill}}rrrr@{}}
\toprule
$n$ & $I_n$ & $B_n$ & Combined \\
\midrule
30 & 1098505 & 1098508 & 1098505 \\
32 & 3710512 & 3710516 & 3710472 \\
34 & 14540249 & 14540253 & 14540249 \\
36 & 48805459 & 48152788 & 48152788 \\
38 & 195225784 & 185248904 & 185248904 \\
40 & 625437455 & 625445574 & 625437455 \\
\addlinespace[3pt]
42 & 2367738378 & 2367738381 & 2367738378 \\
44 & 8164037951 & 8164108774 & 8164037951 \\
46 & 30206363383 & 30206363400 & 30206363383 \\
48 & 109841321412 & 109841321456 & 109841321412 \\
50 & 410482114519 & 410484341036 & 410481163220 \\
52 & 1545973154673 & 1545979985721 & 1545973154673 \\
\addlinespace[3pt]
54 & 5686340799350 & 5686363165871 & 5686331690239 \\
56 & 21952570087613 & 21952642414399 & 21952570087613 \\
58 & 79921062391824 & 79921062391826 & 79921040031251 \\
60 & 314043833076900 & 314043833097991 & 314043833076900 \\
62 & 1136005632924097 & 1133420462135044 & 1133420462135044 \\
64 & 4521252120868480 & 4503599627370496 & 4503599627370496 \\
\bottomrule
\end{tabular*}
\end{table}

\clearpage
\section{Conclusion}
The augmented two-point program has optimum $R_n$, yet no code attains even its integer part at an even length $n\ge18$. The subspace inequality proves this exclusion for $18\le n\le54$, and the residual projection proves it for every even $n\ge56$. Congruences yield larger additive gaps. In the uniform estimate \eqref{eq:unif}, the coefficient $1/4$ in the exponent comes from the volume of a ball of radius about $\sqrt n/2$. Can one replace these balls by smaller supports at every length, or obtain a polynomial lower bound on the relative gap $\gap/R_n$?

At finite lengths, integrality and packing capture different restrictions. Among the 154 lengths studied, the integer kernels give the smaller bound at 133 lengths and local packing at the other 21. Conditioning on complementary pairs improves the smaller of these bounds at four further lengths. The length-26 construction suggests another question. How can one systematically choose unions of cosets whose integer convolution inequalities improve on those of individual subspaces?

\appendix
\section{Finite-Length Calculations}\label{app:finite}
The finite cases of Proposition~\ref{prop:opt} and \eqref{eq:main} reduce to the following integer comparisons. The recurrence following \eqref{eq:polymod} determines $K_i(j)$ from $K_0(j)=1$ and $K_1(j)=n-2j$.
\begin{enumerate}
\item For $n=18,20,\ldots,168$ and $0\le j\le n/2$, substitution of \eqref{eq:params} in \eqref{eq:P} gives $0\le P_j\le F$ and the factorization of $8P_j$ in Section~\ref{sec:LP}.
\item Set $p_0=Z/F$ and take the two pairs of masses in \eqref{eq:two}. Their levels have eigenvalue zero. The masses, including $p_0$, are nonnegative and sum to one. For the even indices $i$, substitution into $x_i=\sum_j p_jK_i(j)$ gives
\[
 \min_i x_i\ge0,\quad (x_0,x_2,x_4)=(1,0,0),\quad x_n+x_{n-2}\le1,\quad \sum_i x_i=VZ/F.
\]

\item Put $M=\lfloor VZ/F\rfloor$. For $n\le54$, take $k$ and $W_j$ as in \eqref{eq:Wpoly}. For $r=M\bmod2^k$, every $j>0$ with $W_j>0$ satisfies
\[
 r(2^k-r)m_jP_j>W_j M(ZV-FM).
\]
This excludes $M$ at all 19 lengths.
\item For the other 57 lengths, take $k=(n-u-9)/2$, which satisfies $1\le k<(n-\sqrt B)/2$. Put $h=2^{k-1}$ and $r=Z(V/h)\bmod F$. At each length,
\[
 h D_k^*\min(r,F-r)>ZF(VZ-MF).
\]
This is precisely the strict reverse of \eqref{eq:proj} at the candidate size. The least ratio of the left side to the right side over positive denominators is $4194304/3573045$ at $n=66$.
\end{enumerate}

For Table~\ref{tab:long} and the full comparison, repeat the computations through 324. For \eqref{eq:triple} test consecutive sizes downwards from $\lfloor R_n\rfloor$, stopping at the first failure to exclude or after 10000 tests. Each successful test alone rules out all larger sizes by taking a subcode. For \eqref{eq:proj} use all integers $1\le k<(n-\sqrt B)/2$. For \eqref{eq:polymod} try all admissible odd primes up to 23 and all nonzero scalar multiples over the prime field. Inapplicable tests leave the rounded augmented bound unchanged.

The bounds use the specified kernel families without any assumption that these families are optimal.

\section{The Unaugmented Two-Point Optimum}\label{app:plain}
We include the exact comparison value for all even $n\ge18$. This avoids inferring an LP optimum from the value of a dual polynomial alone.

\begin{proposition}\label{prop:plain}
For $\eps=-1$, $\LP(n,6)=R_n$. For $\eps=1$ and $n\notin\{30,34\}$ use the following replacements in \eqref{eq:params}:
\begin{align*}
 B'&=(u+1)^2,\qquad W=(u-1)^2,\qquad\gamma'=0,\\
 (A',\beta')&=
 \begin{cases}
 ((u-3)^2,-u(u-2)),& c\le1,\\
 (W,0),& c>1 .
 \end{cases}
\end{align*}
Recompute $\alpha',b',F'$ by the same formulas. Then $\LP(n,6)=Vb'/F'$. At $30$ and $34$ the ratios $\LP(n,6)/V$ are respectively $15642/7227072$ and $22152/12937120$.
\end{proposition}
\begin{proof}
If $\eps=-1$, replace $P$ by $P+\max(\beta,0)(I-J)$. The added operator has nonnegative spectrum and zero constant eigenvalue. Both coefficients at distances $n-2,n$ are now nonpositive and the diagonal coefficient is $Z$. Proposition~\ref{prop:opt} supplies the lower bound on the optimum.

For $\eps=1$ we temporarily suppress primes on the replacement parameters. On writing $z=n-2j$, the eigenvalue is
\[
 (z^2-A)(z^2-B)/8+(\eta_j-1)\beta .
\]
For $c>1$ the nonnegative roots are consecutive on the full even grid. For $c\le1$ the only intermediate grid point is $|z|=u-1$ at odd $j$, where the correction gives zero. This proves the upper bound since $\beta\le0$.

Put $j_0=(n-\sqrt B)/2$, which is even. Assign mass $b/F$ at zero and masses $w_i/F$ at $j_0+i$ for $0\le i\le2$. When $c\le1$, take
\begin{align*}
 w_2&=\frac{[(B+W)/2-n]F+b(n^2-B)}{B-A},\\
 w_1&=F/2,\qquad w_0=F/2-b-w_2 .
\end{align*}
When $c>1$, take
\[
 w_1=\frac{(B-n)F+b(n^2-B)}{B-A},\quad
 w_0=F-b-w_1,\quad w_2=0 .
\]
The occupied nonconstant levels are zeros. Direct substitution gives $\sum p_js_j=0$, $\beta x_n=0$ and therefore $x_4=0$ by the first spectral moment of $P$.

For $n\ge326$, the estimates in \eqref{eq:rough} hold with $b$ in place of $Z$. Indeed $0\le-\beta\le u(u+2)$ and $(n-A)(B-n)\le16(u+1)^2$. In particular $8b/(n^2-B)<3$. If $c\le1$, we have $(B+W)/2\ge n$ and
\[
 (B-A)w_0=[n-(A+W)/2]F-b(n^2-A)>0,
\]
since $n-(A+W)/2=4u+c-5>3$. If $c>1$, then $c\ge3$ and $8b\le2(n^2-A)$ imply $0\le w_1\le F/2$. Thus the masses and $x_n$ are nonnegative. The only odd level is $j_0+1$ with $-2u\le s_{j_0+1}<0$. Its $K_4$ is negative by \eqref{eq:k4} and $4u^2+2u(2n-4)<T$. Hence
\[
 x_{n-i}=-2w_1 K_i(j_0+1)/F\ge0,\qquad i=2,4 .
\]
The orthogonality estimate in Proposition~\ref{prop:opt} applies without change to all interior levels. For $18\le n\le324$ with $\eps=1$, excluding 30 and 34, the displayed masses are nonnegative. Substitution in the inversion formula of Appendix~\ref{app:finite}, step 2, gives $\min_i x_i=0$, $(x_0,x_2,x_4)=(1,0,0)$ and $\sum_i x_i=Vb/F$. These are feasible distributions for the unaugmented program.

At the two exceptions, use the operator
$bI+a\Ak_2+d\Ak_4-35\Ak_{n-4}$, with parameters given below.
\[
\begin{array}{c|rrrrr}
 n&b&a&d&F&j_0\\\hline
 30&15642&2277&262&7227072&11\\
 34&22152&3016&277&12937120&13
\end{array}
\]
In order, the three nonconstant weight numerators at levels $j_0,j_0+1,j_0+2$ are
\begin{align*}
 &(15660,4329990,2865780),\\
 &(209440,9878088,2827440).
\end{align*}
Together with $b$ at zero they sum to $F$. Substitution for $0\le j\le n/2$ gives nonnegative eigenvalues with value $F$ at zero and zeros at those three levels. Dividing the weights by $F$ and inverting at each even distance gives $\min x_i=0$, $x_0=1$, and $x_2=x_4=x_{n-4}=0$. Thus both LP values are certified.
\end{proof}

\section{Conditioning on a Complementary Pair}\label{app:pair}

A vertex and its complement give two simultaneous congruences for the
residual. If either vertex is a codeword, the corresponding congruence
becomes an equality. We retain this extra information when minimizing a
quadratic expression in the two residuals.

\begin{proposition}[Complementary pairs]\label{prop:pair}
For each row of Table~\ref{tab:pair}, every binary code of length $n$ and
minimum distance at least six has at most $U_n$ words. In particular,
\[
 A_2(n-1,5)=A_2(n,6)\le U_n .
\]
\end{proposition}

\begin{table}[!htbp]
\centering
\caption{Bounds from complementary pairs. The last column gives the exact
positive integer $D V^2\Delta_n$ at the excluded size $M=U_n+1$.
Here $\Delta_n$ is the left side of \eqref{eq:conditional} minus the right
side and $D$ clears the certificate denominators.}
\label{tab:pair}
\small
\setlength{\tabcolsep}{4.5pt}
\begin{tabular*}{\linewidth}{@{\extracolsep{\fill}}rrrr@{}}
\toprule
$n$ & $U_n$ & $D$ & $D V^2\Delta_n$\\
\midrule
32 & 3710472 & 800 & 539201188142727168\\
36 & 48804733 & 18 & 1870527072130334720\\
50 & 410481163220 & 20000000000 & 2452942167775423075383150981414912\\
54 & 5686331690239 & 20000000000 & 52631719656699835852278871577591808\\
58 & 79921040031251 & 20000000000 & 579694420953978082120962965272657920\\
62 & 1136004750420022 & 20000000000 & 18204845282988421871834979599567880192\\
\bottomrule
\end{tabular*}
\end{table}

\begin{proof}
By Section~\ref{sec:LP} we may assume $C\subseteq H$ and $M>0$.
For all six lengths, \eqref{eq:params} gives $Z=b$.
Write $\bar f=Jf$, $\bar v=Jv$ and $z=Jw$.
Assign a vertex state $0,1,2$ according as $(f,v)$ equals
$(0,0),(1,0),(0,1)$, respectively. These are all possibilities since
$f+v\le1$. If the states at a vertex and its complement are $i,j$,
then $x=w$ satisfies
\[
 x\equiv b-(0,b,\alpha)_i-(0,\beta,\gamma)_j\pmod3 .
\]
This follows from \eqref{eq:P} and \eqref{eq:wdef}. For $i=1$ we have
$x=-(0,\beta,\gamma)_j$ exactly, since no codeword lies at distance
two or four from a codeword. Interchange $i,j$ for the restrictions on $z$.

\paragraph{The conditional inequality.}
Fix rational parameters $t,\ell,a_1,a_2,b_1,b_2$ with $|t|\le1/2$.
Put $L_{ij}=\ell+(0,a_1,a_2)_i+(0,b_1,b_2)_j$ and define
\begin{align*}
 d_{ij}&=\min_{x,z}\frac{x^2+z^2+2txz+L_{ij}x+L_{ji}z}{2},\\
 H_{ij}&=d_{ij}-d_{i0}-d_{0j}+d_{00},
 \qquad d_1=d_{01}-d_{00},\quad d_2=d_{02}-d_{00}.
\end{align*}
The minimum ranges over the allowed integer pairs above, so $d_{ij}=d_{ji}$.
For $0\le j\le n/2$ write $L_j=a_1+\eta_jb_1+(a_2+\eta_j b_2)s_j$.
Choose
\begin{align*}
 \lambda&=\max_{j>0:P_j>0}\{(1+t\eta_j)P_j-L_j-2\eta_j H_{22}\},\\
 R_0&=\max\{0,\ \beta\lambda-H_{11}-(T-2b)H_{22},\\
    &\hspace{19mm}\gamma\lambda-2H_{12}-(2n-4-2\alpha)H_{22}\}.
\end{align*}
We claim that every such code satisfies
\begin{equation}\label{eq:conditional}
 d_{00}+2\rho[d_1+Td_2+(b-\beta-y)H_{22}]
 \le (1+t)y^2+y(\ell+\rho L_0)+\rho(\lambda y+R_0).
\end{equation}

To average $d_{ij}$, take $i,j$ to be the states of a uniform vertex and its complement. Put $h=x_n$ and $l=x_{n-2}$, reserving $t$ for the quadratic coefficient. With $d_0=0$, the identity $d_{ij}=d_{00}+d_i+d_j+H_{ij}$ gives
\begin{align*}
 \E d_{ij}
 &=d_{00}+2\rho(d_1+Td_2)
    +\rho(H_{11}h+2H_{12}l)\\
 &\quad+\rho H_{22}\big[Th+(2n-4)l+6x_{n-4}\big].
\end{align*}
Indeed $\E[f\bar f]=\rho h$ and $\E[f\bar v]=\rho l$. The term in square brackets equals $\E[v\bar v]/\rho$ by the identity for $\Ak_2^2$ in Section~\ref{sec:LP}.

On the other hand, the actual pair $(w,z)$ is admissible at every vertex. Averaging its objective and using symmetry under $J$ gives
\[
 \E d_{ij}\le \E\big[w^2+t wz+(\ell+a_1f+a_2v+b_1\bar f+b_2\bar v)w\big].
\]
Put $C_*=(1+t)y^2+(\ell+\rho L_0)y$, the contribution of the constant character. At level $k>0$, $w$ has multiplier $-P_k$ on $f$. Parseval and the definition of $\lambda$ therefore give
\begin{align*}
 \E d_{ij}
 &\le C_*+\sum_{k>0}\big[(1+t\eta_k)P_k-L_k\big]P_k\pi_k\\
 &\le C_*+\rho\lambda(P'-F\rho)+2\rho H_{22}(J'-F\rho).
\end{align*}
Here $P',J'$ are the two expectations from Section~\ref{sec:outer}. Levels with $P_k=0$ contribute zero to both sums. Substituting
\[
 P'-F\rho=y+\beta h+\gamma l,\qquad
 J'-F\rho=\beta+bh+\alpha l+3x_{n-4}-b+y
\]
cancels the terms in $x_{n-4}$. After division by $\rho$, the coefficients of $h$ and $l$ remaining on the right are the last two entries in the maximum defining $R_0$. Their combined contribution is at most $R_0$ since $h,l\ge0$ and $h+l\le1$. This proves \eqref{eq:conditional}.

\paragraph{Lattice minima.}
Let $G_{ij}$ denote the quadratic objective defining $d_{ij}$. Start with an admissible candidate $(x_0,z_0)$. Every admissible displacement is of the form $(3A,3B')$ with integers $A,B'$ and zero displacement in each fixed coordinate. The increase in $2D G_{ij}$ divided by three is
\[
 U(A^2+{B'}^2)+2T'AB'+aA+cB',
 \qquad U=3D,\qquad T'=3Dt ,
\]
where $a=D(2x_0+2tz_0+L_{ij})$ and $c=D(2z_0+2tx_0+L_{ji})$. Set the linear coefficient of each fixed coordinate to zero. This does not change the expression for admissible displacements.

It suffices to check nonnegativity for the eight nonzero steps in $\{-1,0,1\}^2$. To see this, change signs and interchange coordinates as needed to obtain $A\ge B'\ge0$, transforming $T',a,c$ accordingly. The increase divided by three equals
\begin{align*}
 &(A-B')(U+a)+B'\big[2(U+T')+a+c\big]\\
 &\qquad+U(A-B')(A-B'-1)+2(U+T')B'(A-1).
\end{align*}
The first two terms are nonnegative by the axial and diagonal tests. The last two are nonnegative by integrality and $U\ge|T'|$. Thus if the tests hold, $d_{ij}=G_{ij}(x_0,z_0)$. For each parameter choice below, a minimizer is obtained by testing candidates with each free coordinate in $\{r-3,r,r+3\}$, where $r\in\{-1,0,1\}$ represents its residue class.

\paragraph{The six certificates.}
For $n=32,36$ use $(t,\ell,a_1,a_2,b_1,b_2)$ equal to
\begin{align*}
 &(69,-262,0,524,-938,524)/400,\\
 &(1,7,0,58,-34,-72)/9,
\end{align*}
respectively. For $n=50,54,58,62$, take $a_1=-8$ and divide the five parameter entries on each row of the following table by $10^{10}$.
\begin{center}
\small
\setlength{\tabcolsep}{5pt}
\begin{tabular}{@{}rrrrrr@{}}\toprule
$n$ & $10^{10}t$ & $10^{10}\ell$ & $10^{10}a_2$ & $10^{10}b_1$ & $10^{10}b_2$\\\midrule
50&965126381&$-8069747239$&18069747239&18069747239&$-18069747239$\\
54&879388801&8241222399&18241222399&$-18241222399$&$-18241222399$\\
58&810382556&25137704662&$-36758469775$&$-55137704662$&$-18379234887$\\
62&747013174&$-8505973652$&18505973652&18505973652&$-18505973652$\\\bottomrule
\end{tabular}
\end{center}

Substitution of the nine values $d_{ij}$ and the spectral levels $1\le j\le n/2$ gives $R_0=0$ in all six cases. In increasing order of $n$, the maximum defining $\lambda$ is attained at levels $1,1,2,2,1,2$, respectively.

Substituting $M=U_n+1$, $\rho=M/V$ and $y=b-F\rho$ in \eqref{eq:conditional} gives $DV^2\Delta_n$ as in Table~\ref{tab:pair}. Each entry exceeds $DV^2/10^{10}$, excluding this size. Taking subcodes excludes every larger size. Puncturing and parity extension complete the proof.
\end{proof}

\section{The Local Packing Bound}\label{app:outer}

The linear program in Section~\ref{sec:outer} involves three entries of the
distance distribution and the variable $S$. We give its relation to $R_n$
and evaluate it at the lengths used for comparison.

\begin{proposition}[Local packing]\label{prop:outer}
For every even $n\ge18$ the maximum defining $B_n$ is attained and
\begin{equation}\label{eq:outerall}
 A_2(n-1,5)=A_2(n,6)\le B_n\le\lfloor R_n\rfloor .
\end{equation}
In particular,
\begin{equation}\label{eq:outertwo}
\begin{aligned}
 A_2(35,5)=A_2(36,6)&\le 48\,152\,788,\\
 A_2(61,5)=A_2(62,6)&\le 1\,133\,420\,462\,135\,044 .
\end{aligned}
\end{equation}
For even $18\le n\le324$, the last inequality in \eqref{eq:outerall} is strict exactly when $n$ belongs to the following set of 21 lengths.
\begin{equation}\label{eq:outerlist}
\begin{gathered}
 \{36,\ 38,\ 62,\ 64,\ 68,\ 96,\ 98,\ 104,\ 138,\ 140,\ 146,\\
 148,\ 192,\ 194,\ 200,\ 254,\ 256,\ 260,\ 320,\ 322,\ 324\}.
\end{gathered}
\end{equation}
\end{proposition}

\begin{proof}
Section~\ref{sec:outer} maps every nonempty even code to a feasible
point with $S=F|C|/V$. The reduction in Section~\ref{sec:LP} preserves cardinality and the distance constraint. For any feasible point the two inequalities involving $P'$
and $J'$ imply
\[
 S\le (P'+J')/2\le P'=b+\beta h+\gamma l
 \le b+\max(0,\beta,\gamma)=Z .
\]
A singleton code gives $S=F/V$. Restrict to $S\ge F/V$ without changing
the supremum. The resulting region is closed and lies in the compact box
\[
 [0,1]^2\times[0,L_n+L_{n-2}]\times[F/V,Z].
\]
This proves attainment. Multiplication by $V/F$ and rounding down give
\eqref{eq:outerall} by \eqref{eq:R} and parity extension.

We use the nine residuals $r_i$ in Section~\ref{sec:outer}. A nonnegative combination of the $r_i$ that equals $qS-p$ with $q>0$
proves $S\le p/q$. To prove equality it suffices to give a feasible point
with this value of $S$.

\paragraph{Two short certificates.}
Table~\ref{tab:outer} lists the two primal points. Direct substitution
gives the following identities, valid for all $h,l,t,S$ at the stated
lengths,
\begin{equation}\label{eq:shortdual}
\begin{aligned}
 n=36:\quad 750r_2+15r_5+7r_6+12r_7&=24S-6630,\\
 n=62:\quad 108r_2+18r_3+3r_5+r_7&=2S-1752 .
\end{aligned}
\end{equation}
Only the first seven rows enter these identities. The remaining two inequalities hold at the proposed primal points.

\begin{table}[!htbp]
\centering
\caption{Exact optima of the local packing program at two lengths. The
last column gives the fractional part discarded in computing $B_n$.}
\label{tab:outer}
\small
\begin{tabular*}{\linewidth}{@{\extracolsep{\fill}}rrrrrrr@{}}
\toprule
$n$ & $F$ & $(h,l,t)$ & $\max S$ & $B_n$ & $U_n-B_n$ & $V\max S/F-B_n$\\
\midrule
36 & 197120 & $(0,3/4,189/2)$ & $1105/4$ & 48152788 & 651945 & $60/77$\\
62 & 1782144 & $(0,0,310)$ & $876$ & 1133420462135044 & 2584288284978 & $124/4641$\\
\bottomrule
\end{tabular*}
\end{table}

The residuals at the primal points, with denominators cleared, are
\begin{align*}
 4r^{(36)}&=(-1,0,-3,-378,0,0,0,-324540,-175410),\\
 r^{(62)}&=(-1,0,0,-310,0,-4,0,-350145,-136710).
\end{align*}
Thus both vectors are componentwise nonpositive, and each combination
in \eqref{eq:shortdual} vanishes at its listed point. Substituting the two
optima and $V=2^{n-1}$ proves \eqref{eq:outertwo}. Here $U_n$ denotes
the complementary-pair bound of Table~\ref{tab:pair}.

\paragraph{The comparison for $18\le n\le324$.}
For the 133 even lengths outside \eqref{eq:outerlist}, use the pair
$(h,l)$ from the proof of Proposition~\ref{prop:opt} and set
\[
 t=(Z-bh-\alpha l-\beta)/3,\qquad S=Z .
\]
Equation~\eqref{eq:far} gives $t=x_{n-4}$, and this choice gives $P'=J'=Z$. The first four
inequalities hold by construction, and $r_6=r_7=0$. Substitution in
$r_5,r_8,r_9$ gives nonpositive values at all 133 lengths. Thus
$\max S=Z$ and $B_n=\lfloor R_n\rfloor$ there.

For the remaining lengths put $y=(h,l,t,S)^{\mathsf T}$ and write
$r_i=a_i y-d_i$. The following sets $I$ specify four tight rows at a maximizing point for each indicated length.
\[
\begin{array}{c@{\qquad}l}
 I & n\\ \hline
 \{2,5,6,7\} &36,\ 96,\ 104,\ 138,\ 192,\ 200,\ 324\\
 \{2,3,5,7\} &62,\ 146,\ 254,\ 320\\
 \{1,3,5,9\} &64,\ 98,\ 140,\ 194,\ 256,\ 322\\
 \{3,7,8,9\} &38,\ 68,\ 148,\ 260
\end{array}
\]
Let $A_I$ have rows $a_i$ for $i\in I$, let $d_I=(d_i)_{i\in I}$,
and put $e_4=(0,0,0,1)^{\mathsf T}$. Substitution of the parameters
at the indicated lengths gives $\det A_I\ne0$ and
\[
 y^*=A_I^{-1}d_I,\qquad w=(A_I^{\mathsf T})^{-1}e_4,\qquad
 a_i y^*\le d_i\ (1\le i\le9),\qquad w>0 .
\]
For every feasible $y$ we therefore have
$S=w^{\mathsf T}A_Iy\le w^{\mathsf T}d_I=y^*_4$. Since every entry of $w$ is positive, equality forces $A_Iy=d_I$, so $y^*$ is the unique maximizer at each of these 21 lengths.
The minimum of $\lfloor VZ/F\rfloor-\lfloor Vy^*_4/F\rfloor$
in the four groups, in order, is
$653\,658$, $2\,587\,717\,950\,080$, $17\,661\,175\,009\,296$
and $9\,976\,882$. Each minimum is positive, proving
\eqref{eq:outerlist}.
\end{proof}

\section*{Acknowledgment}
\phantomsection
\addcontentsline{toc}{section}{Acknowledgment}
AI tools assisted with the mathematical arguments, the choice of parameters, the comparison of earlier bounds, and the editing of this manuscript.

\clearpage
\phantomsection


\addcontentsline{toc}{section}{References}
\begin{thebibliography}{99}
\small
\setlength{\itemsep}{3pt}
\bibitem{del}
P. Delsarte, ``An algebraic approach to the association schemes of coding theory,'' \emph{Philips Res. Rep. Suppl.}, no. 10, 1973.
\bibitem{rv}
C. Roos and C. de Vroedt, ``Upper bounds for $A(n,4)$ and $A(n,6)$ derived from Delsarte's linear programming bound,'' \emph{Discrete Math.}, vol. 40, nos. 2--3, pp. 261--276, 1982, doi: \href{https://doi.org/10.1016/0012-365X(82)90126-1}{10.1016/0012-365X(82)90126-1}.
\bibitem{br}
A. E. Brouwer, ``Small binary codes: Table of general binary codes,'' accessed Dec. 21, 2026. [Online]. Available: \url{https://aeb.win.tue.nl/codes/binary-1.html}
\bibitem{best}
M. R. Best, A. E. Brouwer, F. J. MacWilliams, A. M. Odlyzko, and N. J. A. Sloane, ``Bounds for binary codes of length less than 25,'' \emph{IEEE Trans. Inf. Theory}, vol. 24, no. 1, pp. 81--93, Jan. 1978.
\bibitem{mel02}
B. Mounits, T. Etzion, and S. Litsyn, ``Improved upper bounds on sizes of codes,'' \emph{IEEE Trans. Inf. Theory}, vol. 48, pp. 880--886, 2002.
\bibitem{mel07}
B. Mounits, T. Etzion, and S. Litsyn, ``New upper bounds on codes via association schemes and linear programming,'' \emph{Adv. Math. Commun.}, vol. 1, pp. 173--195, 2007.
\bibitem{sch}
A. Schrijver, ``New code upper bounds from the Terwilliger algebra and semidefinite programming,'' \emph{IEEE Trans. Inf. Theory}, vol. 51, pp. 2859--2866, 2005.
\bibitem{gms}
D. C. Gijswijt, H. D. Mittelmann, and A. Schrijver, ``Semidefinite code bounds based on quadruple distances,'' \emph{IEEE Trans. Inf. Theory}, vol. 58, no. 5, pp. 2697--2705, May 2012.
\bibitem{tsdp}
P.-C. Tseng, C.-Y. Lai, and W.-H. Yu, ``Semidefinite programming bounds for binary codes from a split Terwilliger algebra,'' \emph{Des. Codes Cryptogr.}, vol. 91, pp. 3241--3262, 2023.
\bibitem{avz}
E. Agrell, A. Vardy, and K. Zeger, ``A table of upper bounds for binary codes,'' \emph{IEEE Trans. Inf. Theory}, vol. 47, no. 7, pp. 3004--3006, Nov. 2001.
\bibitem{czl}
Z. Chen, L. Zhu, and F. Long, ``A cutting-plane method for exact-size code bounds, with fifteen new upper bounds for binary codes,'' Zenodo, preprint, ver. 1, Oct. 23, 2026, doi: \href{https://zenodo.org/records/23599648}{10.5281/zenodo.23599648}.
\bibitem{ty}
P.-C. Tseng and W.-H. Yu, ``Integer projections and capacity: New upper bounds for binary codes,'' Dec. 2026, \href{https://arxiv.org/abs/2612.18146v1}{arXiv:2612.18146v1}.
\bibitem{fr}
F. R. C. Freitas, ``An improved upper bound for binary codes of length 22 and minimum distance 6,'' Zenodo, preprint, Dec. 14, 2026, doi: \href{https://zenodo.org/records/25202448}{10.5281/zenodo.25202448}.
\bibitem{cw}
A. E. Brouwer, ``Bounds for constant weight codes,'' accessed Dec. 21, 2026. [Online]. Available: \url{https://aeb.win.tue.nl/codes/Andw.html}
\end{thebibliography}
\end{document}